\documentclass[pdflatex,sn-mathphys-num]{sn-jnl}

\usepackage{graphicx}%
\usepackage{multirow}%
\usepackage{amsmath,amssymb,amsfonts}%
\usepackage{amsthm}%
\usepackage{mathrsfs}%
\usepackage[title]{appendix}%
\usepackage{xcolor}%
\usepackage{textcomp}%
\usepackage{manyfoot}%
\usepackage{booktabs}%
\usepackage{algorithm}%
\usepackage{algorithmicx}%
\usepackage{algpseudocode}%
\usepackage{listings}%
\usepackage{subcaption}%
\usepackage{placeins}%
\usepackage{adjustbox}%
\usepackage{array}%
\usepackage{url}%
\usepackage[strings]{underscore}%
\usepackage{float}%
\PassOptionsToPackage{export}{adjustbox}
\newcommand{\proc}[1]{\textsc{#1}}
\newcommand{\algbegin}[2]{\par\noindent\textbf{#1:} #2\par}
\newcommand{\algend}{\par}
\newcommand{\algline}[2]{\par\noindent\hangindent=\dimexpr #1em\relax\hspace*{\dimexpr #1em\relax}#2\par}
\newcommand{\algsec}[1]{\par\smallskip\noindent\textbf{#1}\par}
\newcommand{\kw}[1]{\textbf{#1}}
\newcommand{\cmt}[1]{\textit{\{#1\}}}
\theoremstyle{thmstyleone}%
\newtheorem{theorem}{Theorem}%
\newtheorem{lemma}{Lemma}%

\theoremstyle{thmstyletwo}%

\theoremstyle{thmstylethree}%
\newcounter{myalg}

\begin{document}

\title[Escape from $L$-shaped or Rectangle-shaped Rooms]{Escape from $L$-shaped or Rectangle-shaped Rooms}

\author[1]{\fnm{Arnob} \sur{Dey}}\email{deyarnob087@gmail.com}

\author[2]{\fnm{Shaheena} \sur{Sultana}}\email{shaheena.sultana@seu.edu.bd}

\author*[1]{\fnm{Md. Manzurul} \sur{Hasan}}\email{manzurul@aiub.edu}

\author[3]{\fnm{Shin-ichi} \sur{Nakano}}\email{nakano@gunma-u.ac.jp}

\affil*[1]{\orgname{American International University-Bangladesh}, \orgaddress{\city{Dhaka}, \country{Bangladesh}}}

\affil[2]{\orgname{Southeast University}, \orgaddress{\city{Dhaka}, \country{Bangladesh}}}

\affil[3]{\orgname{Gunma University}, \orgaddress{\city{Maebashi}, \country{Japan}}}


\abstract{A floorplan is a partition of an axis-aligned rectangle, which forms the outer boundary of the floorplan, into a set of smaller rectangles called rooms. Floorplans are commonly used to model layouts in areas such as architecture and VLSI design. In some applications, a room may not be rectangular and may have a more complex shape. Thus the problem becomes more challenging. In this paper, we consider a more general floorplan in which each room is either rectangular or $L$-shaped, where an $L$-shaped room consists of six alternating horizontal and vertical segments; we call such a layout an $L$-shaped floorplan. Even though we consider only rectangular and $L$-shaped floorplan, the problem still remains non-trivial because of incorporating the shape of $L$. Given an integer $n$, an efficient enumeration algorithm for ordinary floorplans with $n$ rooms is known, generating each floorplan in $O(1)$ time.  Here, we design an efficient enumeration algorithm for $L$-shaped floorplans with $n$ rooms that generates each floorplan in $O(1)$ time using a tree structure over floorplans with at most $n$ rooms. We also design an algorithm to enumerate all safe $L$-shaped floorplans with $n$ rooms, where a room is safe if it has a simple (short and monotone) escape route to the boundary of the outer rectangle. This algorithm also uses a tree structure over safe floorplans with at most $n$ rooms and generalizes the safe floorplan enumeration algorithm for ordinary floorplans. It enumerates each safe $L$-shaped floorplans without duplication in $O(n^2)$ worst-case time with $O(n)$ space.}



\maketitle

\section{Introduction}

\begin{figure}[htbp]
    \centering
    
    \begin{subfigure}{0.32\linewidth}
        \centering
        \includegraphics[
            width=\linewidth,
            clip
        ]{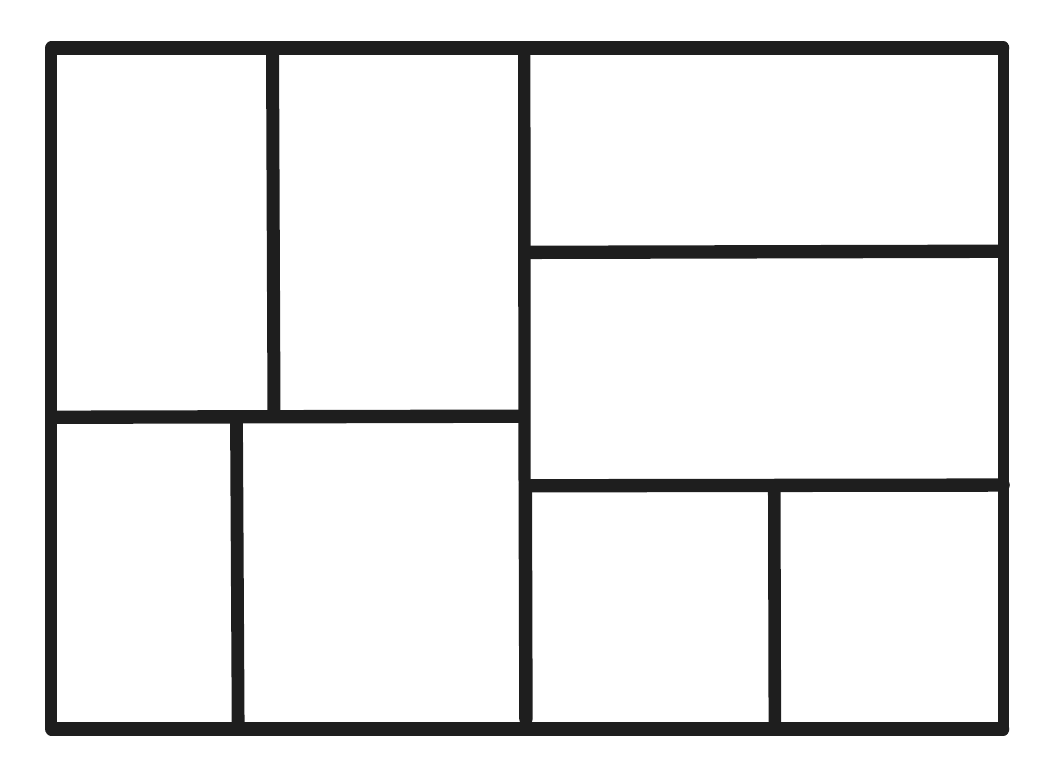}
        \caption{A floorplan} 
        \label{ordinary_floorplan}
    \end{subfigure}
    \hfill
    \begin{subfigure}{0.32\linewidth}
        \centering
        \includegraphics[
            width=.870\linewidth,
            clip
        ]{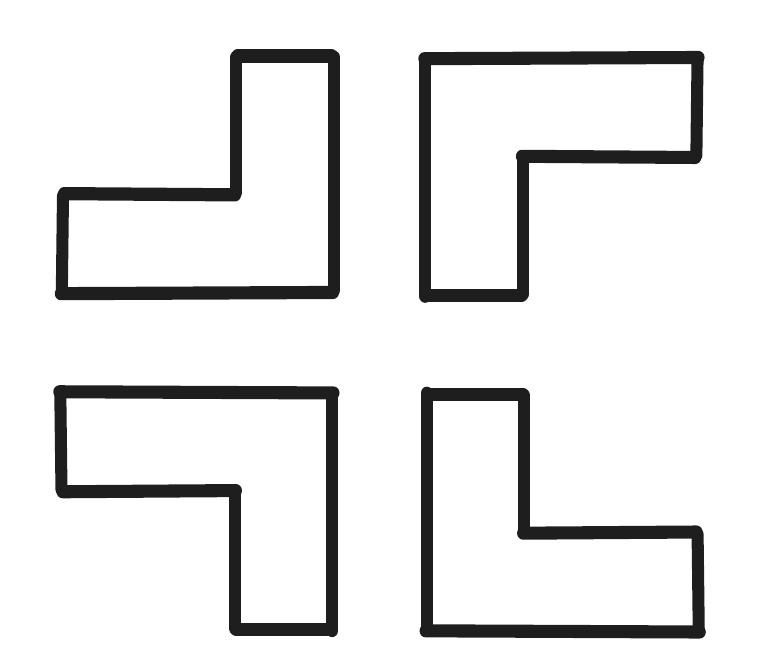}
        \caption{Four $L$-shaped rooms} 
        \label{L_shaped_rooms}
    \end{subfigure}
    \hfill
    \begin{subfigure}{0.32\linewidth}
        \centering
        \includegraphics[
            width=\linewidth,
            clip
        ]{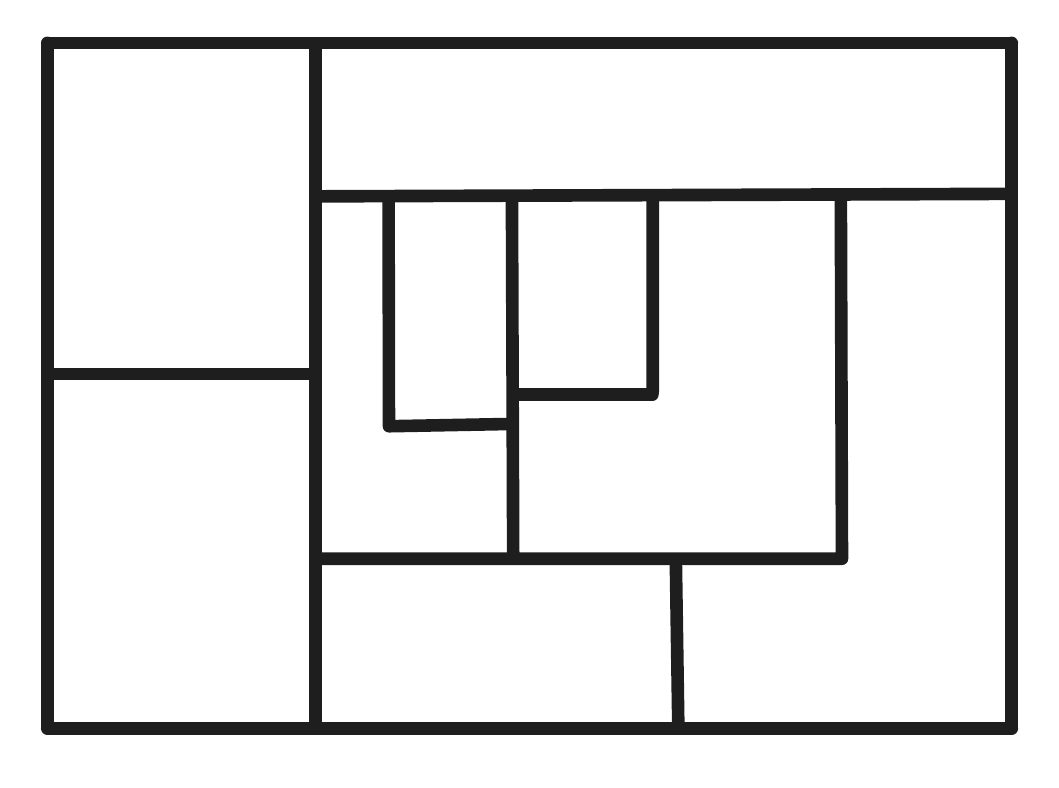}
        \caption{An $L$-shaped floorplan} 
        \label{L_shaped_floorplan}
    \end{subfigure}

    \caption{Visualization of the differences of the ordinary and the $L$-shaped floorplans}
    \label{Ordinary_L_shaped_floorplan}
\end{figure}

\begin{figure}[!htbp]
    \centering

    \includegraphics[
        width=0.85\textwidth,
        height=0.95\textheight,
        keepaspectratio,
        clip
    ]{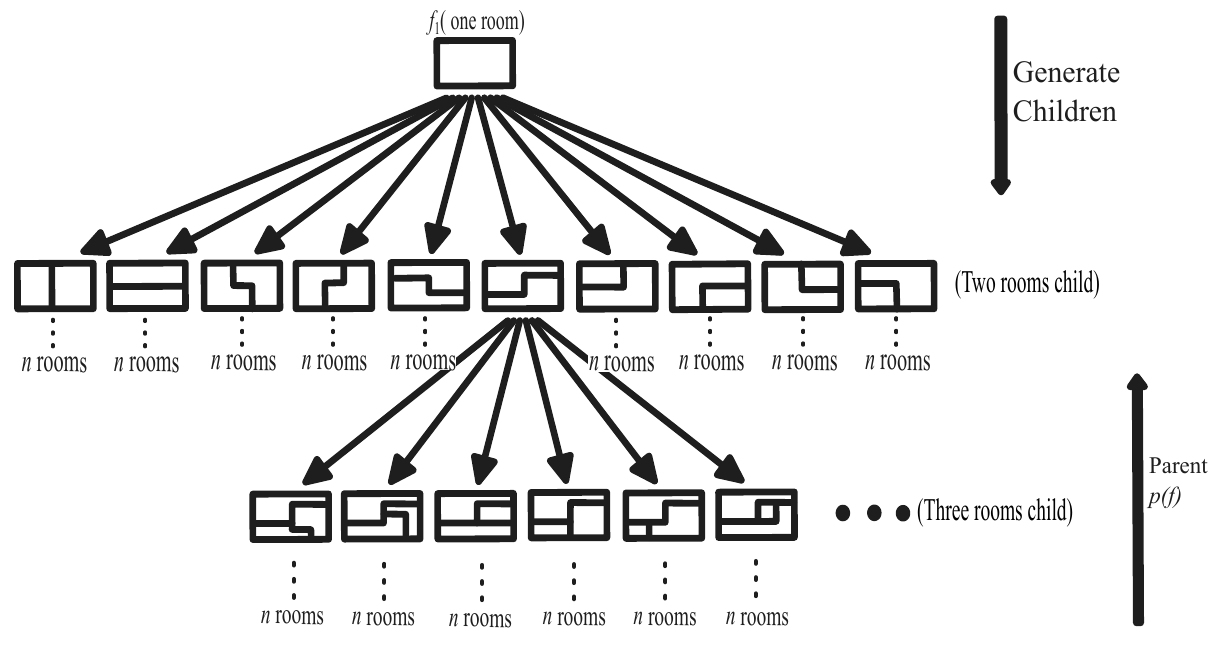}
    \caption{A small visualization of the family tree of the $L$-shaped floorplan}
    \label{L_sahped_tree_small}

\end{figure}

A floorplan is a partition of an axis-aligned rectangle, which is the outer boundary of that floorplan, into smaller rectangles called rooms. See an example in Fig.~\ref{ordinary_floorplan}. In this paper, we consider more general floorplan, in which each room is either rectangle or $L$-shaped, which is a shape consisting of six alternating horizontal and vertical segments and a reflex vertex. We call such floorplan an $L$-shaped floorplan. Nakano~\cite{Ref_7,Ref_8} gave an algorithm for enumerating floorplan with $n$ rooms where all rooms are rectangle. In this paper, we design an algorithm to enumerate all $L$-shaped floorplans. See Fig.~\ref{L_shaped_rooms} and Fig.~\ref{L_shaped_floorplan} for getting clear understanding of $L$-shaped rooms structure and $L$-shaped floorplan. The algorithm use a tree structure of all $L$-shaped floorplans having at most $n$ rooms. The algorithm enumerates each $L$-shaped floorplan in $O(n)$ time. Fig.~\ref{L_sahped_tree_small} represents the tree structure of $L$-shaped floorplan.

We also propose an algorithm for enumerating all safe $L$-shaped floorplans with $n$ rooms where safe means each room has a short and monotone escape path, which is defined later in Section~\ref{algosec} safe escape paths. Kimura et al.~\cite{Ref_15} proposed an algorithm for enumerating with \(n\) rooms and the algorithm enumerate each safe floorplan in \(O(n^2)\) with $O(n)$ space. Their model, however, is restricted to rectangle-shaped rooms and does not include $L$-shaped rooms. This assumption does not hold for many real-world architectural layouts. $L$-shaped rooms are common in practice --- for example, corner apartment units, rooms adjacent to staircases or elevator shafts, rooms formed around structural columns, especially keeping a big space for a bathroom inside the room, which can be the leg of any $L$-shaped room are frequently $L$-shaped rather than rectangle-shaped. Furthermore, related rectangular and rectilinear partitioning models also arise in VLSI floor-planning~\cite{Ref_23,Ref_25}, although the escape-number constraint considered here is motivated by building evacuation. Sun and Sarrafzadeh~\cite{Ref_26} studied floor-planning with both rectangular and $L$-shaped modules via graph dualization, and Raveena and Shekhawat~\cite{Ref_14} investigated floorplans with $L$-shaped outer boundaries. Furthermore, while various non-rectangular partitionings have been explored in the context of orthogonally convex and rectilinear graph drawings~\cite{Ref_17,Ref_19}, none of these works address escape-route safety or provide an enumeration algorithm under an escape-number constraint. If room shapes are generalized to both $L$-shapes and rectangle-shapes, the algorithm of Kimura et al.~\cite{Ref_15} fails for three reasons: (1) it cannot define the parent of a floorplan using the cases they provided; (2) it cannot correctly count neighboring rooms, because an $L$-shaped room has more edges than a rectangle-shaped room; and (3) can not generate all possible child floor plans, as the rules are incomplete for $L$-shaped rooms.

Reverse-search and combinatorial generation techniques have been applied to
several planar structures, including rooted triangulations, plane
triangulations, plane trees, and triconnected plane
triangulations~\cite{Ref_3,Ref_4,Ref_5,Ref_9,Ref_10}. Several algorithms have also
been proposed for enumerating rectangular floor plans, floor plans with columns, and floor plans with walls~\cite{Ref_1,Ref_2,Ref_7,Ref_8,Ref_11,Ref_12,Ref_13}. Related orthogonal and rectilinear graph-drawing models further demonstrate the close relationship between floor-plan representations and planar graph drawing. These include box-rectangular drawings~\cite{Ref_16}, orthogonally convex drawings~\cite{Ref_17}, optimal orthogonal drawings of planar graphs~\cite{Ref_18}, and linear-time rectilinear drawings of subdivisions of triconnected plane graphs~\cite{Ref_19}. Moreover, essential geometric insights into these structures are provided by foundational studies on planar graph drawing~\cite{Ref_21}, rectangular drawings~\cite{Ref_22}, rectangle-of-influence drawings~\cite{Ref_24}, and $L$-shaped point-set embeddings~\cite{Ref_20}. A brief survey of rectangulation-generation algorithms is given in Section~1 of~\cite{Ref_6}.

\begin{figure}[htbp]
    \centering
    
    \begin{minipage}[t]{0.48\linewidth}
        \begin{subfigure}[t]{0.48\linewidth}
            \centering
            \includegraphics[
                width=\linewidth,
                trim=0 20 0 0,
                clip
            ]{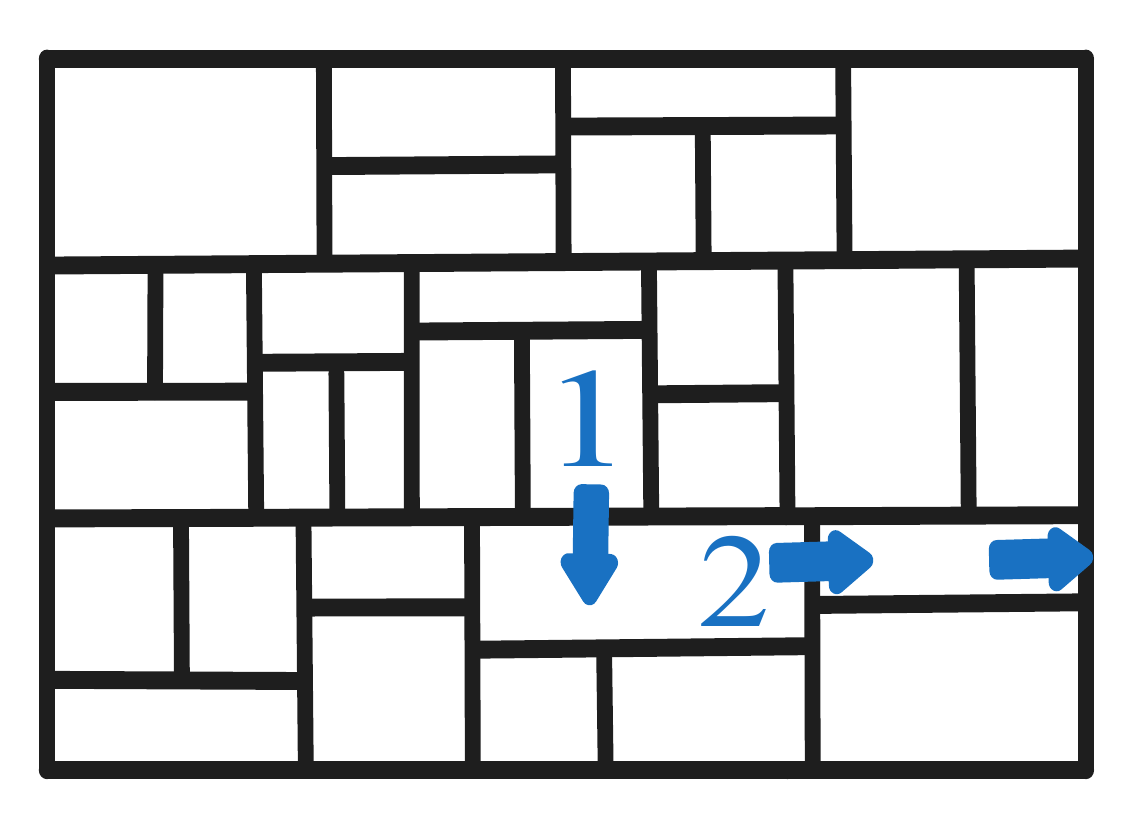}
            \caption{A safe path of a floorplan} 
            \label{fig:kimura_a}
        \end{subfigure}
        \hfill
        \begin{subfigure}[t]{0.48\linewidth}
            \centering
            \includegraphics[
                width=.98\linewidth,
                trim=0 12 0 0,
                clip
            ]{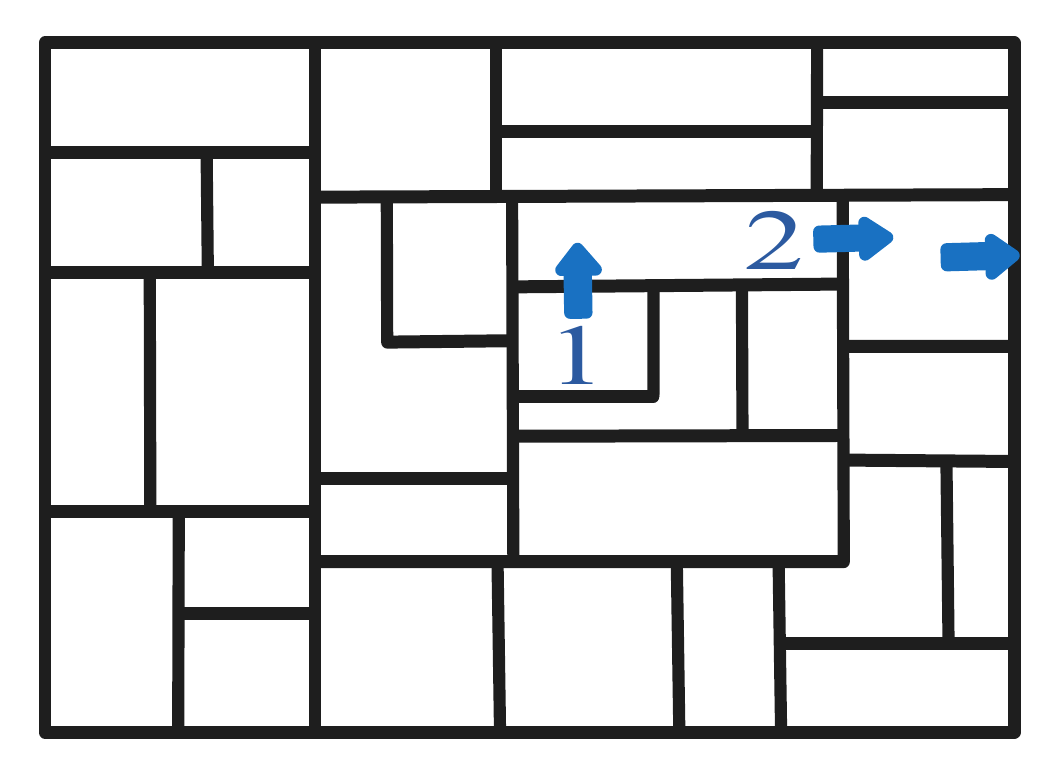}
            \caption{A safe path of an $L$-shaped floorplan} 
            \label{fig:kimura_b}
        \end{subfigure}
    \end{minipage}
    \hfill 
    \begin{minipage}[t]{0.48\linewidth}
        \begin{subfigure}[t]{0.48\linewidth}
            \centering
            \includegraphics[
                width=\linewidth,
                trim=0 20 0 0,
                clip
            ]{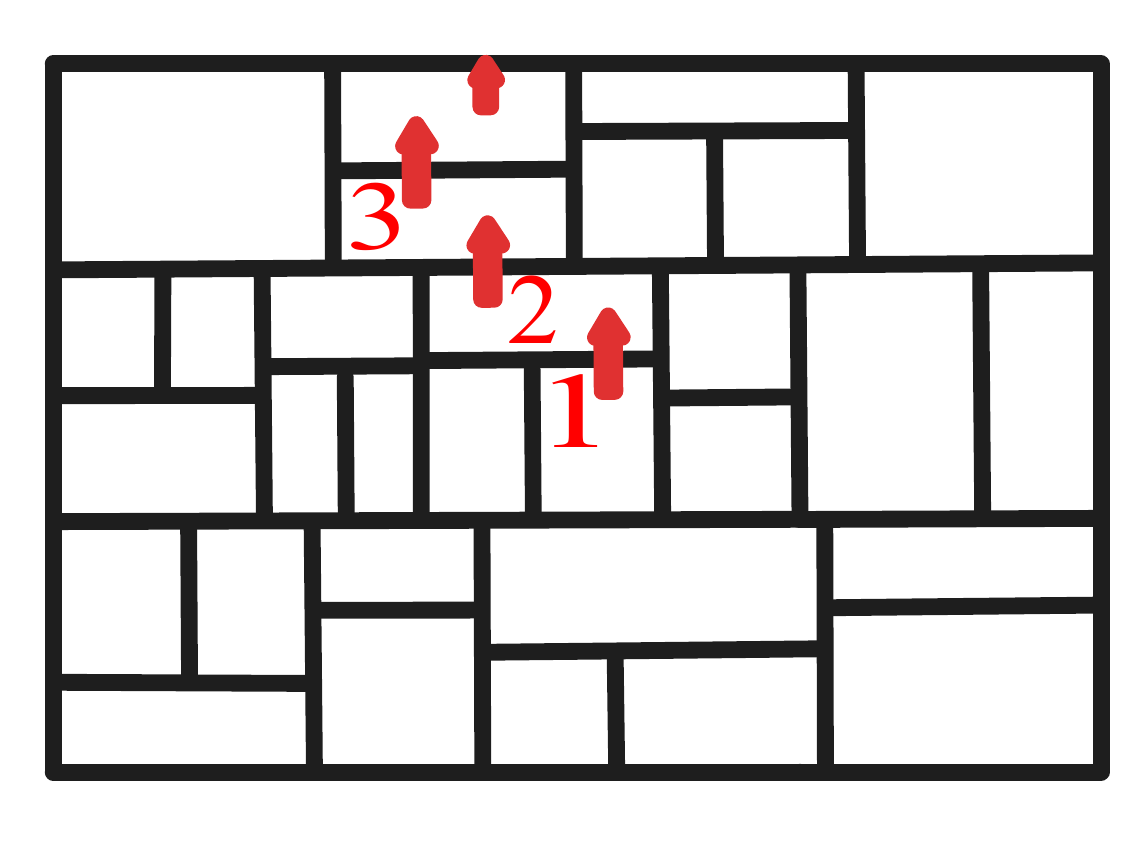}
            \caption{An unsafe path of a floorplan} 
            \label{fig:kimura_c}
        \end{subfigure}
        \hfill
        \begin{subfigure}[t]{0.48\linewidth}
            \centering
            \includegraphics[
                width=0.90\linewidth,
                trim=0 20 0 0,
                clip
            ]{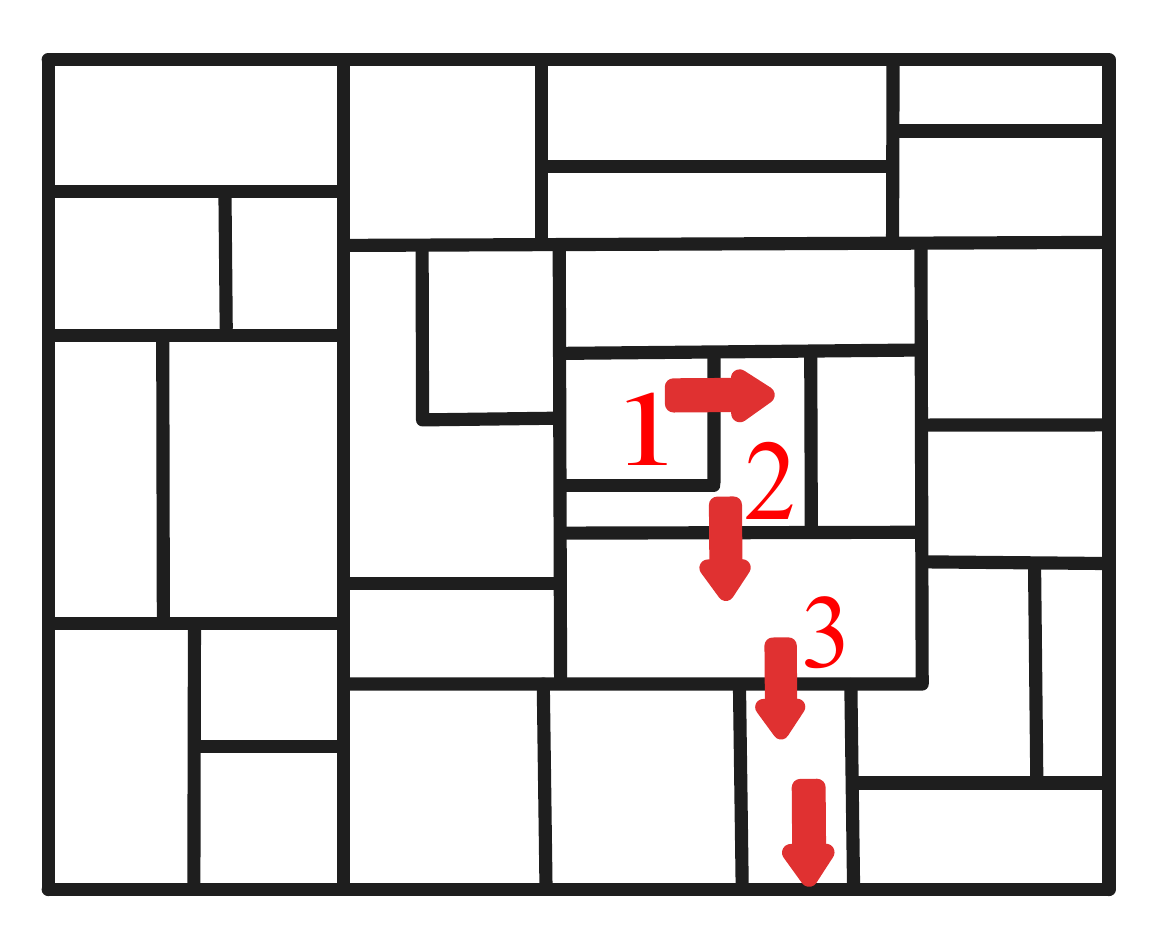}
            \caption{An unsafe path of an $L$-shaped floorplan} 
            \label{fig:kimura_d}
        \end{subfigure}
    \end{minipage}

    \caption{Safe and unsafe paths of ordinary floorplan and $L$-shaped floorplan when escape number $e$=2.}
    \label{Safe_unsafe_floorplans}
\end{figure}

In this paper, we develop an efficient algorithm to construct the complete set of valid $n$-room $L$-shaped floorplans and an algorithm for all possible floorplans having at most escape number $e$. This provides a foundation for subsequent multi-criteria decision-making in floor plan design. 

We design a reverse-search enumeration algorithm that generates all admissible floorplans having $n$ rooms—consisting of only rectangular rooms, only $L$-shaped rooms, or a mixture of both—without duplication. We also define seven structural cases for the parent--child relationship: $Optional-right-type$, $Two-sided$, $H-faced-one-sided$, $W-faced-one-sided$, $Both-faced-one-sided$ and $W-fallback$ and $H-fallback$-type removals for an $L$-shaped lower-right corner room. The $Bottom-type$ and $Right-type$ cases for the rectangle-shaped lower-right corner room removal are adapted from the rectangular framework of Kimura et al.~\cite{Ref_15}. Furthermore, we analyze how $L$-shaped insertions and removals affect directional escape numbers across the family tree, showing that exact four-quadrant escape numbers can be computed in $O(n)$ time via cycle-safe multi-source BFS (Algorithm~\ref{algorithm_bfs}), and that all rescuing maximal south/east rays $\mathcal{M}_{\mathrm{rescue}}(f)$ can be identified in $O(n^2)$ worst-case time and $O(n)$ working space (Algorithm~\ref{algorithm_finding}). Additionally, we design a safe ray-lookahead enumeration algorithm (Algorithm~\ref{algorithm-3}) that generates all valid $n$-room floorplans (rectangular, $L$-shaped, or mixed) with escape number at most $e$ without duplication, spending $O(n)$ time per visited node in Normal Mode and $O(n^2)$ worst-case time per visited node under ray lookahead (evaluating any root-to-leaf generating sequence in $O(n^3)$ worst-case time) using $O(n)$ working space.

The rest of the paper is organized as follows. Section~\ref{prili} introduces the preliminaries. Section~\ref{tree} describes the family-tree structure. Section~\ref{algosec} describes the algorithm and proves the theorems. Section~\ref{datastructure} presents the data structure, and Section~\ref{conclu} concludes the paper.

\FloatBarrier
\section{Preliminaries}
\label{prili}

A floorplan is a partition of an axis-aligned rectangle called the outer rectangle into smaller rectangles called rooms. See an example in Fig.~\ref{ordinary_floorplan}. We consider a more general floorplan as follows. An $L$-shaped floorplan is a partition of an axis-aligned rectangle called the outer rectangle into rooms where each room is either a rectangle or an $L$-shaped polygon (See Fig.~\ref{L_shaped_floorplan} for examples), which is a simple polygon consisting of six alternating horizontal and vertical segments. In $L$-shaped polygon has exactly one reflex corner point. We assume no four rooms share a point on their boundary.

\begin{figure}[H]
    \centering
    \captionsetup{aboveskip=4pt, belowskip=0pt}
    \captionsetup[subfigure]{aboveskip=2pt, belowskip=0pt}

    \begin{subfigure}[t]{0.48\textwidth}
        \centering
        \includegraphics[
            width=0.8\linewidth,
            height=0.17\textheight,
            keepaspectratio,
            trim=40 205 40 200,
            clip
        ]{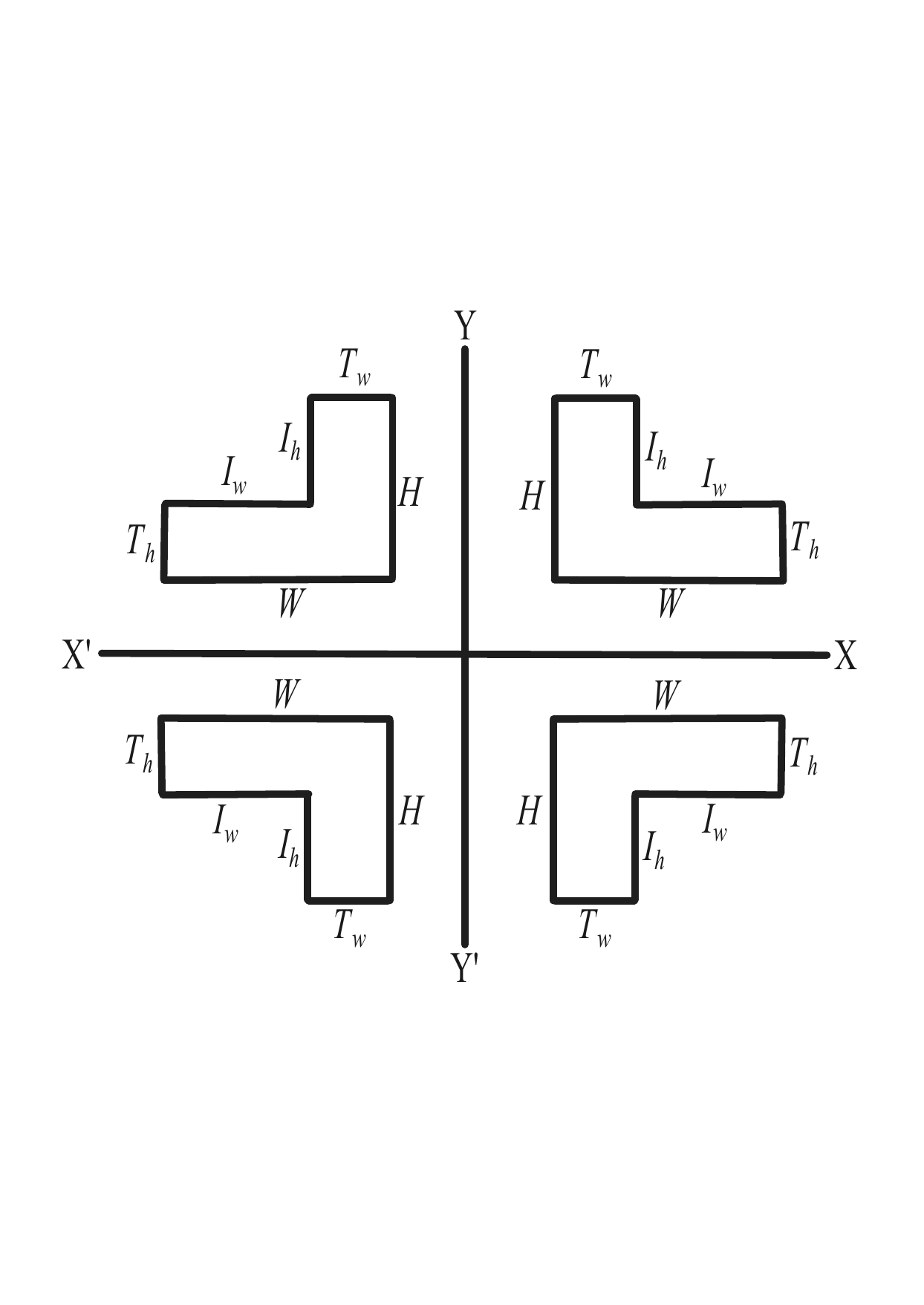}
        \caption{Axis-based names of all edges.}
        \label{Naming}
    \end{subfigure}\hfill
    \begin{subfigure}[t]{0.48\textwidth}
        \centering
        \includegraphics[
            width=0.8\linewidth,
            height=0.17\textheight,
            keepaspectratio,
            trim=30 200 18 200,
            clip
        ]{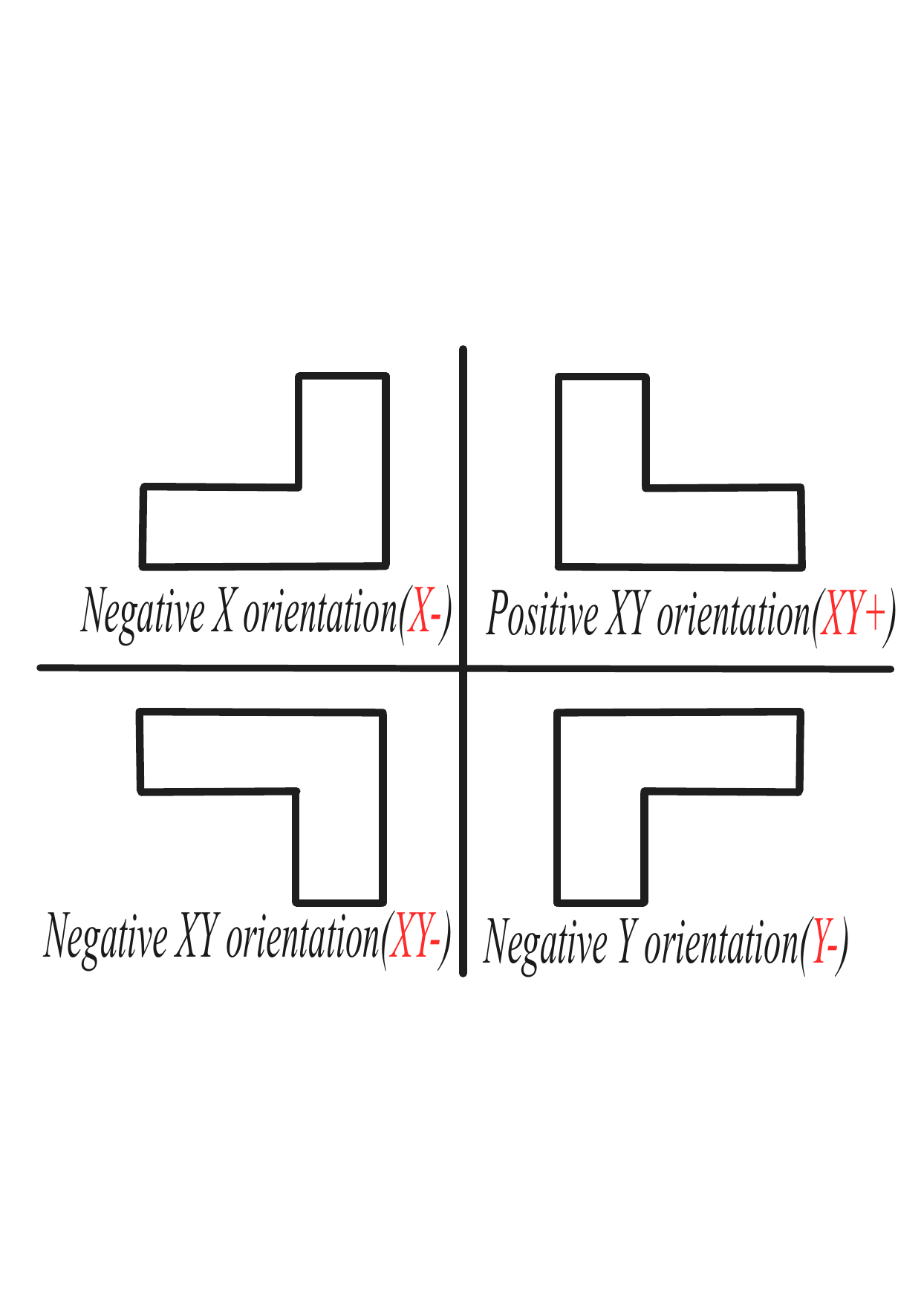}
        \caption{Axis-based orientations name.}
        \label{Orientation_name_fig}
    \end{subfigure}

    \vspace{5pt}

    \begin{subfigure}[t]{0.48\textwidth}
        \centering
        \includegraphics[
            width=0.8\linewidth,
            height=0.15\textheight,
            keepaspectratio,
            clip
        ]{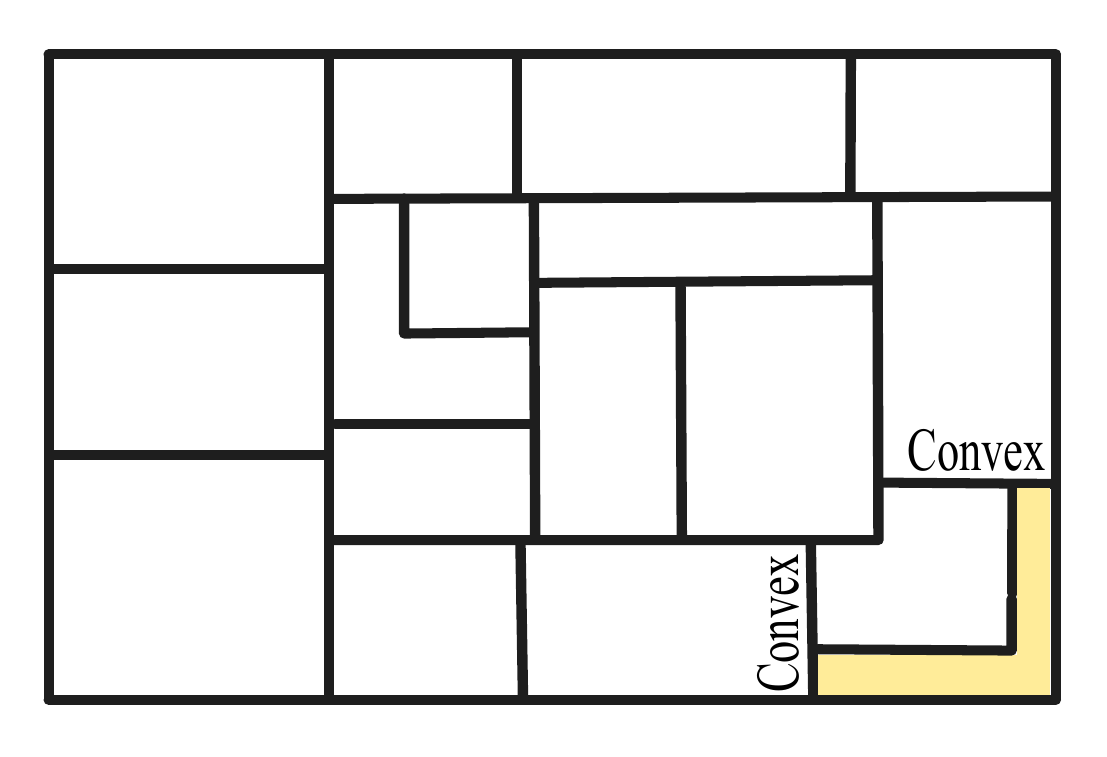}
        \caption{Convex-type child insertion.}
        \label{Convex_fig}
    \end{subfigure}\hfill
    \begin{subfigure}[t]{0.48\textwidth}
        \centering
        \includegraphics[
            width=0.8\linewidth,
            height=0.15\textheight,
            keepaspectratio,
            clip
        ]{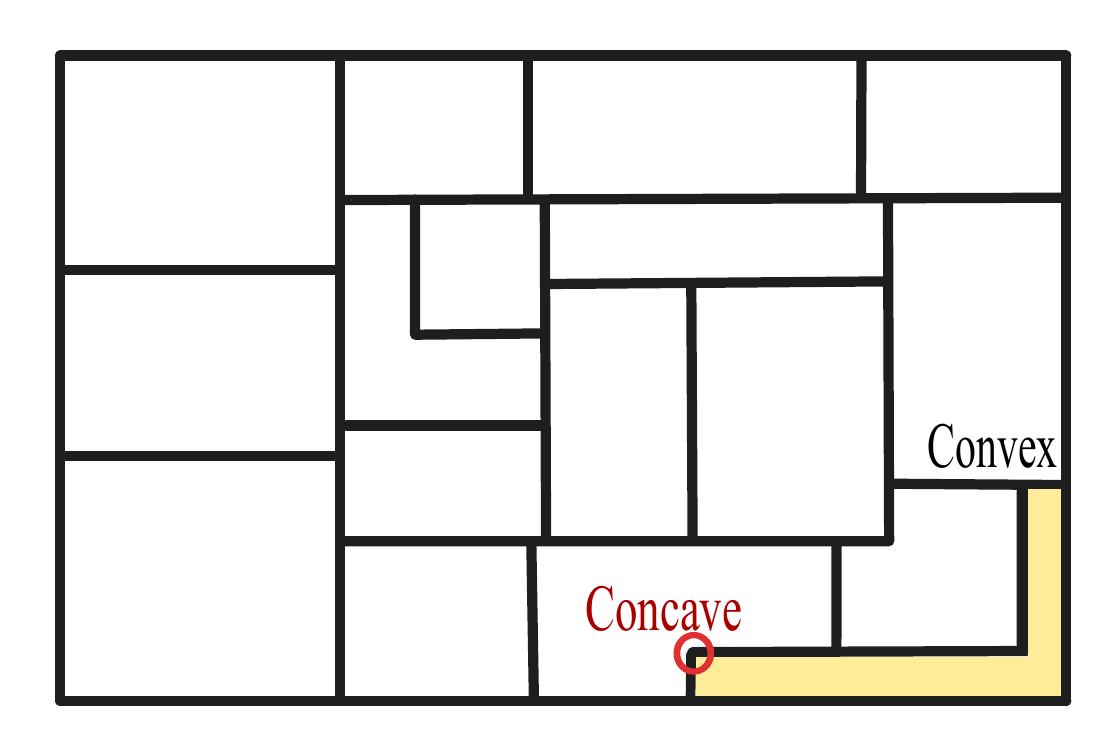}
        \caption{Concave-type child insertion.}
        \label{Concave_fig}
    \end{subfigure}

    \caption{Axis-based naming conventions and child insertion types.}
    \label{fig:combined_naming_insertion}
\end{figure}

For an $L$-shaped room, let $H$ be the longest vertical segment, $W$ be the longest horizontal segment. $I_h$ is the vertical segment containing the reflex vertex, $I_w$ is the vertical segment containing the reflex vertex. $T_h$ is the shorter vertical segment not ccontaining the reflex corner point and $T_w$ is the shorter horizontal segment not containing the reflex vertex, as shown in Fig.~\ref{Naming}. Here the word “top” does not necessarily indicate an uppermost position in the $L$-shaped room.
Let's take the common endpoint of the $H$ and $W$ as the reference point. The $L$-shaped room having the $W$ extending from the reference point to the positive x-direction and $H$ extending from the point to the positive y-direction is called the \emph{positive XY orientation (XY+)}. The $L$-shaped room having both $H$ and $W$ both extending in the negative y-direction and negative x-direction, respectively, is called the \emph{negative XY orientation (XY-)}. It has \emph{negative X orientation (X-)} if $W$ extends in the negative x-direction and $H$ extends in the positive y-direction.  Similarly, it has \emph{negative y orientation (Y-)} if $W$ extends in the positive x-direction and $H$ extends in the negative y-direction. For clear understanding, look at Fig.~\ref{Orientation_name_fig}.

If an upper-left corner of a newly inserted lower-right corner room (note that an $L$-shaped room has two such corners) protrudes into a neighboring rectangular room and turns it into an $L$-shaped room, we call this child a \emph{``Concave''}-type child. Otherwise, if the both upper-left corners merge with any edge of a neighboring room, the child is a \emph{``Convex''}-type child. For instance, see Fig.~\ref{Convex_fig} and Fig.~\ref{Concave_fig}.

\section{Family Tree}
\label{tree}

\begin{figure}[!htbp]
    \centering
    \includegraphics[height=\textwidth, angle=90]{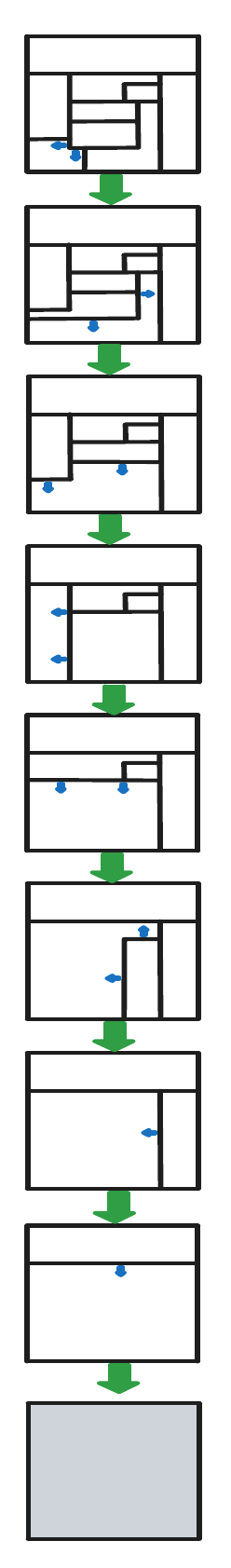}
    \caption{Example of a removing-sequence. The arrows within the floorplan show which way to remove the edges.}
    \label{removing_sequence}
\end{figure}

In this section, we first define the parent operation and construct a tree structure among the $L$-shaped floorplans with at most $n$ rooms.
Given an $L$-shaped floorplan $f$ with two or more rooms, we define the parent $L$-shaped floorplan $p(f)$ of $f$ having one less rooms, as follows. Note that the sequence $f, p(f), p(p(f)), \ldots$ always ends with the floorplan with one rectangle-shaped room. See an example in Fig.~\ref{removing_sequence}. So this defines a tree structure among the $L$-shaped floorplans.
We have the following cases based on the bottom-right corner room, which is the room having the lower right corner of the outer rectangle.

\FloatBarrier

\newcounter{parentcase}
\newcounter{subparentcase}[parentcase] 
\refstepcounter{parentcase}\label{rectangle_case}\textbf{Case \theparentcase:} If the lower right corner room is a rectangle-shaped room:
Let $v$ is the upper left corner point of a lower right corner room in $f$.\\

\begin{figure}[htbp]
    \centering
    \begin{subfigure}{0.30\linewidth}
        \centering
        \includegraphics[
            width=\linewidth,
            clip
        ]{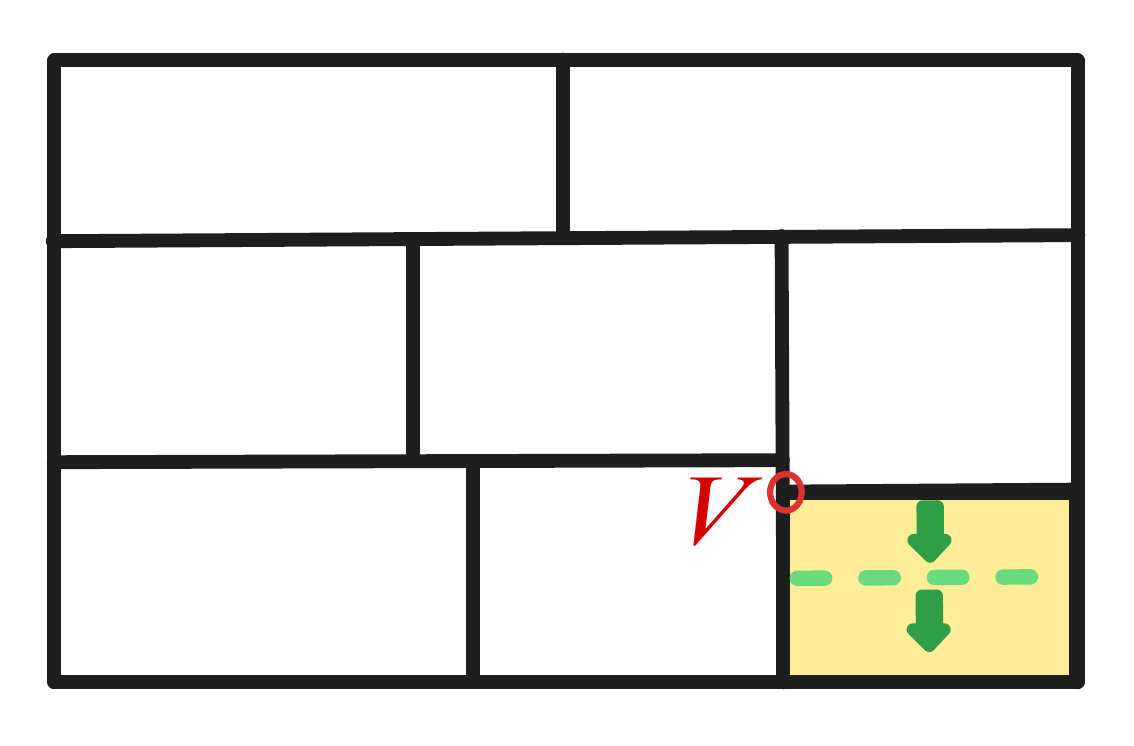}
        \caption{Bottom-type} 
        \label{Bottom_type}
    \end{subfigure}
    \hfill
    \begin{subfigure}{0.30\linewidth}
        \centering
        \includegraphics[
            width=.89\linewidth,
            clip
        ]{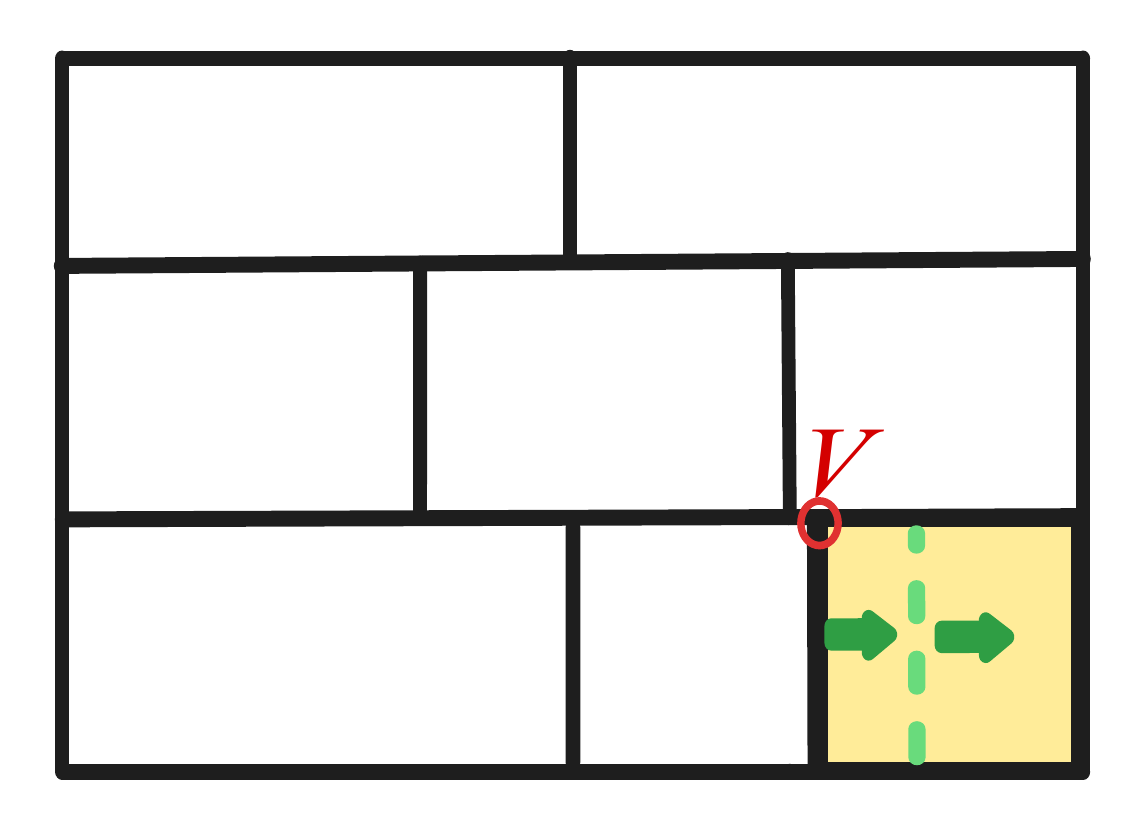}
        \caption{Right-type} 
        \label{Right_type}
    \end{subfigure}
    \hfill
    \begin{subfigure}{0.30\linewidth}
        \centering
        \includegraphics[
            width=.82\linewidth,
            trim=10 10 10 10,
            clip
        ]{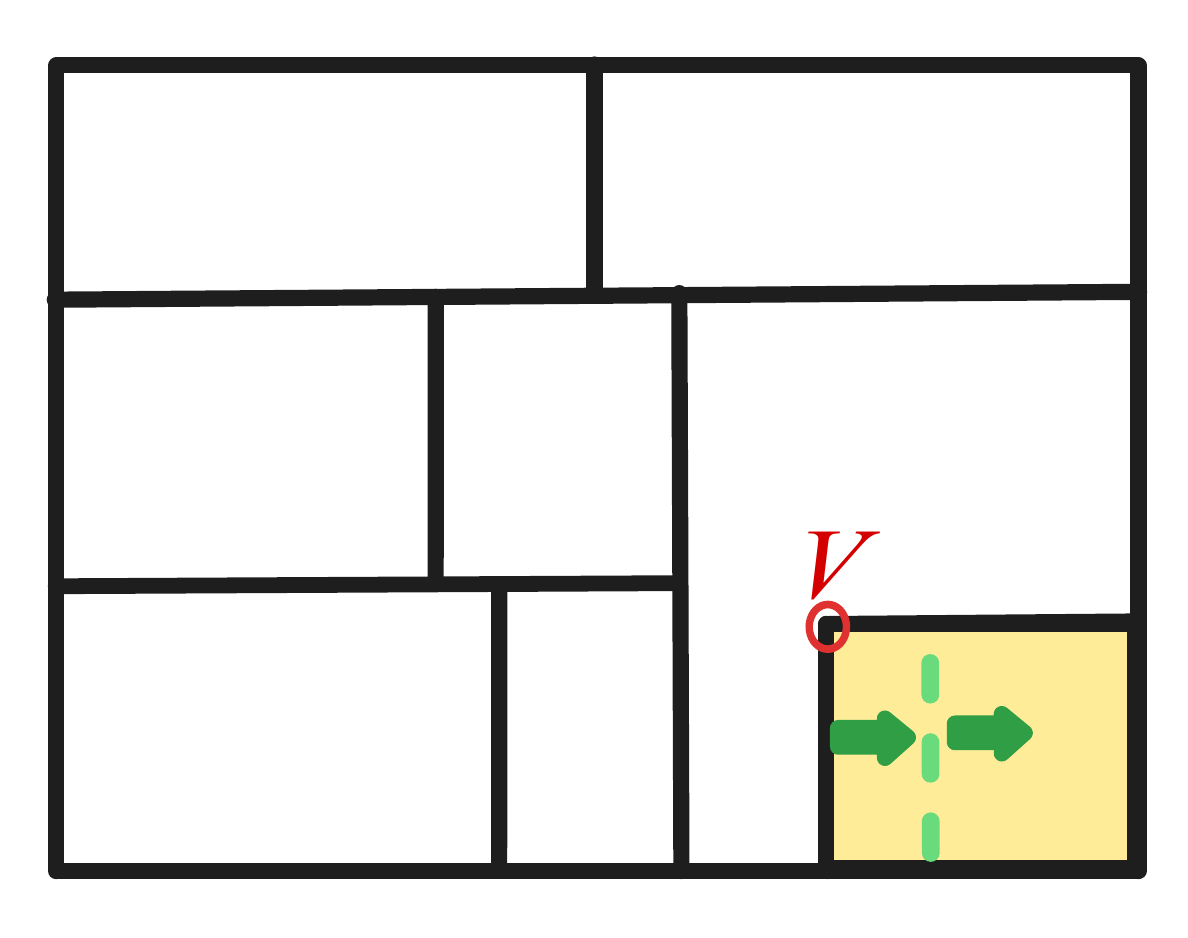}
        \caption{Optional-right-type} 
        \label{Oprional_right_type}
    \end{subfigure}
    \caption{Generating child flooplan according to Case~\ref{R_case1a}, Case~\ref{R_case1b} and Case~\ref{R_case1c}. The arrows within the floorplan show which way to remove the edges.}
    \label{Right_type_bottom_type}
\end{figure}

\renewcommand{\thesubparentcase}{\theparentcase(\alph{subparentcase})}
\refstepcounter{subparentcase}\label{R_case1a}
\textbf{Case \thesubparentcase}: No horizontal boundary segment is incident to $v$ from the west. Take the north wall downward until it touches the south wall of $r_{lr}$. The new floor plan has a fewer room than the previous one, and it is called the parent floor plan $p(f)$ of the floor plan $f$. Here, the child $f$ is a \emph{``Bottom-type''} child of $p(f)$~\cite{Ref_15}. Fig.~\ref{Bottom_type} shows the process.

\refstepcounter{subparentcase}\label{R_case1b}
\textbf{Case \thesubparentcase}: Case~\ref{R_case1a} does not apply, and no vertical boundary segment is incident to $v$ from the north. Move the west wall rightward to the outer wall. The derived floor plan is $p(f)$, having one less room than the floor plan $f$. The child floorplan $f$ is a \emph{``Right-type''} child of it's parent $p(f)$~\cite{Ref_15}. See the process in Fig.~\ref{Right_type}.

\refstepcounter{subparentcase}\label{R_case1c}
\textbf{Case \thesubparentcase}: If $v$ has neither a horizontal line segment from left nor a vertical line segment from the top, dragging the left edge to the right and the upper edge downward both can make the parent definition clear by removing only one room. But they make two different parents, which is not allowed for making a tree structure. So, we will make the parent by dragging the left edge to the right until it coincides with the right edge, which will make an identical parent floorplan of that child floorplan. The child floorplan made by following this case will be a \emph{``Optional-right-type''} child of the parent floorplan $p(f)$. Fig.~\ref{Oprional_right_type} is an example of this case.\\

\FloatBarrier

\refstepcounter{parentcase}\label{L_case2}
\textbf{Case \theparentcase}: If the lower right corner room is an $L$-shaped room with negative $X$ orientation \emph{(X-)}, the argument is similar for other orientations, such as $XY+$ and $XY-$. So omitted. Note that the $Y-$ orientation is omitted because it requires a small rectangular room at its bottom-right side, preventing it from occupying the lower-right corner.\\

\begin{figure}[!htbp]
    \centering
    
    \begin{subfigure}[b]{0.68\textwidth}
        \centering
        \includegraphics[
            height=\textwidth,
            angle=90,
        trim = 10 0 0 0
        ]{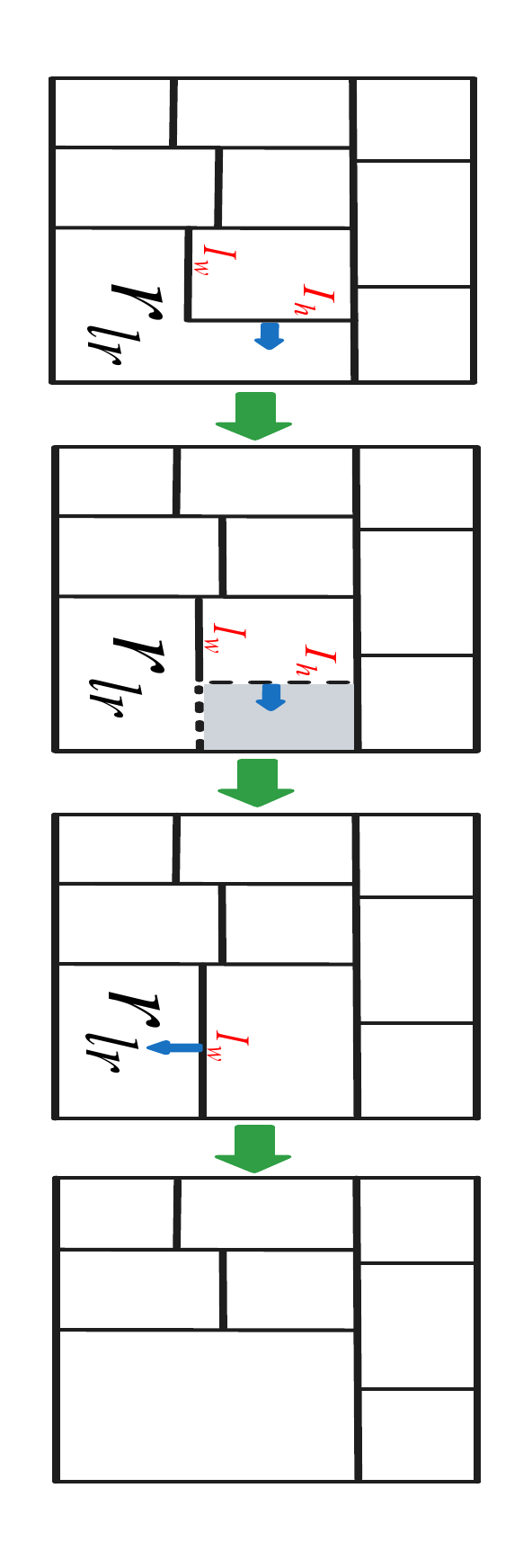}
        \caption{Two-sided} 
        \label{Two_sided_fig}
    \end{subfigure}
    \hfill 
    \begin{subfigure}[b]{0.31\textwidth}
        \centering
        \includegraphics[
            height=\textwidth,
            width=0.70\textwidth,
            angle=90
        ]{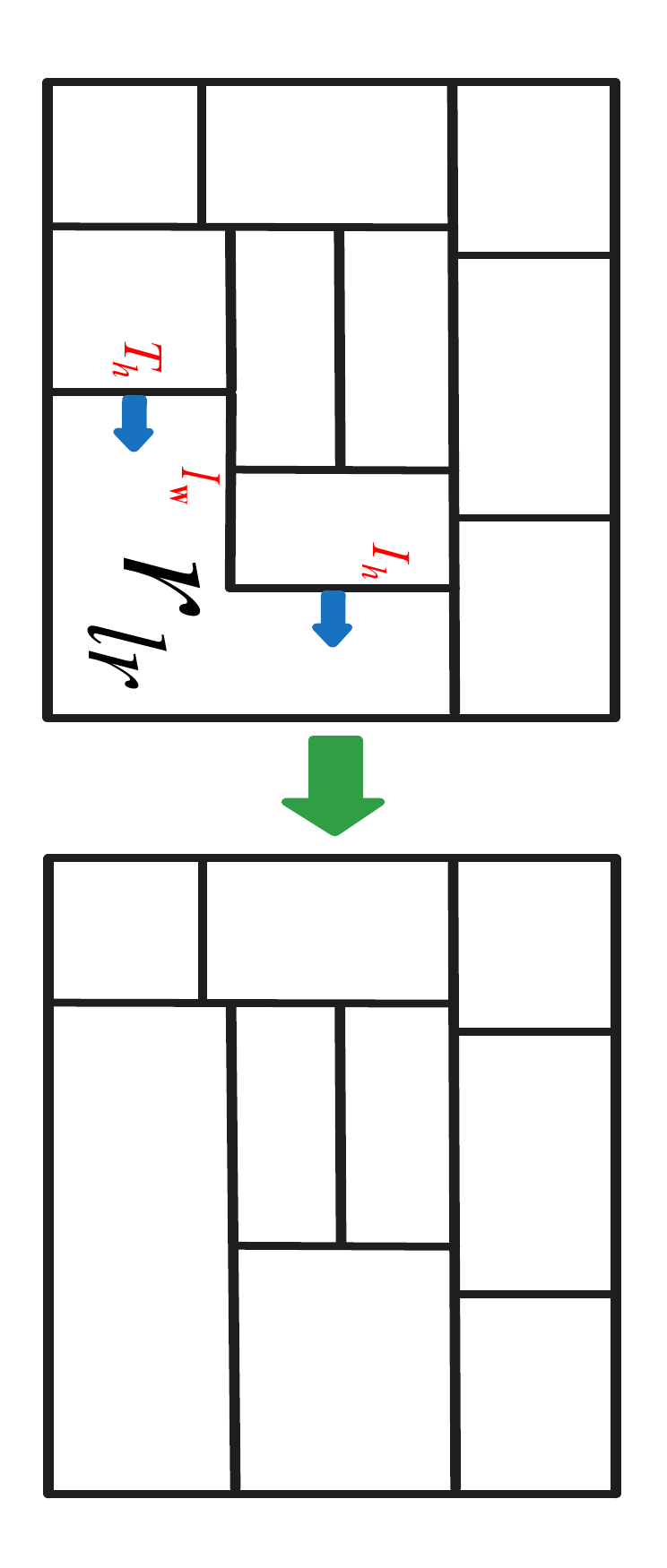}
        \caption{$H$-faced-one-sided} 
        \label{H-faced_one_sided_fig}
    \end{subfigure}

    \vspace{8pt} 

    \begin{subfigure}[b]{0.48\textwidth}
        \centering
        \includegraphics[
            width=\textwidth,
            trim=0 0 0 0
        ]{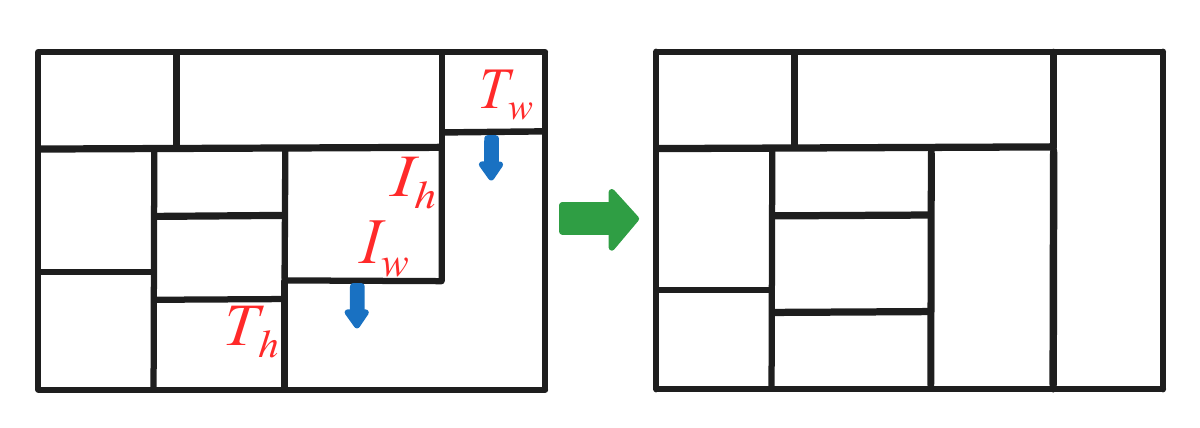}
        \caption{$W$-faced-one-sided} 
        \label{W-faced_one_sided_fig}
    \end{subfigure}
    \hfill 
    \begin{subfigure}[b]{0.48\textwidth}
        \centering
        \includegraphics[
            height=.37\textwidth,
            width=\textwidth,
            trim=0 20 0 0
        ]{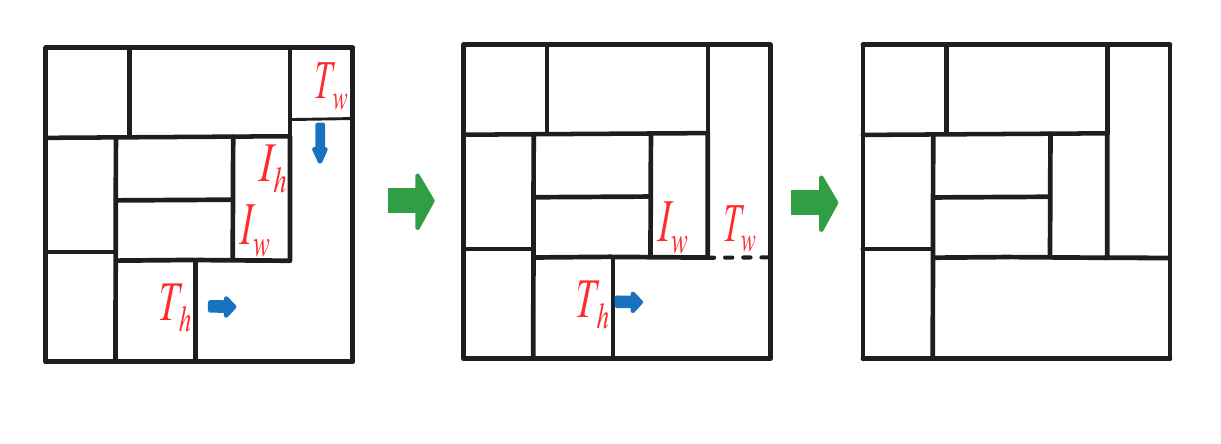}
        \caption{Both-faced-one-sided} 
        \label{Both-faced_one_sided_fig}
    \end{subfigure}

     \vspace{8pt}
     
    \begin{subfigure}[b]{0.48\textwidth}
        \centering
        \includegraphics[
            width=\textwidth,
            trim=0 0 0 0
        ]{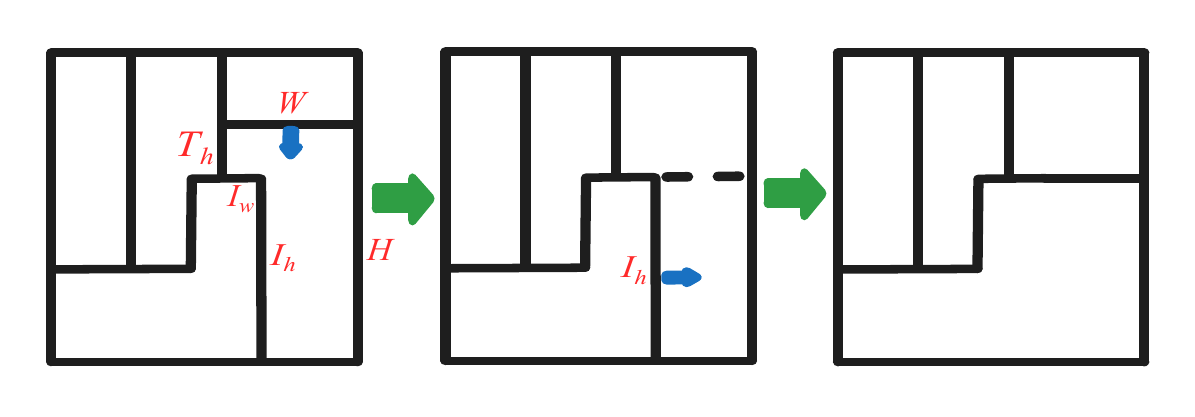}
        \caption{$W$-fallback} 
        \label{W_fallback_fig}
    \end{subfigure}
    \hfill 
    \begin{subfigure}[b]{0.48\textwidth}
        \centering
        \includegraphics[
            width=\textwidth,
            trim=0 7 0 0
        ]{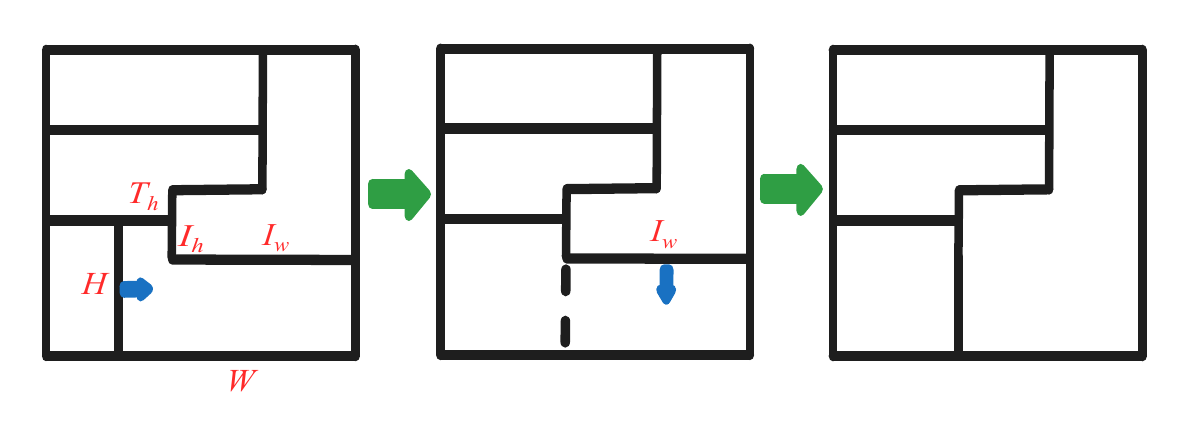}
        \caption{$H$-fallback} 
        \label{H_fallback_fig}
    \end{subfigure}

    \caption{Generating child floorplan according to Case~\ref{L_case2a}, Case~\ref{L_case2b}, Case~\ref{L_case2c}, Case~\ref{L_case2d} and Case~\ref{L_case2e}.  The arrows within the floorplan show which way to remove the edges.}
    \label{One_sided_two-sided}
\end{figure}

\refstepcounter{subparentcase}\label{L_case2a}
\textbf{Case \thesubparentcase:} The endpoint of the inner height ($I_h$) other than the reflex vertex of the lower right corner room does not lie on a vertical line segment's endpoint, and the endpoint of the inner width ($I_w$) other than the reflex vertex does not lie on a horizontal line segment's endpoint of any other neighbor room. Even if $I_h$, $I_w$, or both have no horizontal line and no vertical line segment extending from the left, the top, or both sides, we follow the steps described here. In this case, drag $I_h$ toward the corresponding height, $H$ of that room until it coincides with $H$. This transforms $r_{lr}$ into a rectangle-shaped room. After that, drag the extended $I_w$ toward the corresponding width $W$ of that room until it coincides with $W$. The resulting floor plan $p(f)$ is the parent floor plan of $f$, where $p(f)$ has one fewer room than $f$. In this case, we drag two edges toward two different sides. Following this case, the created child $f$ will be a \emph{``Two-sided''} child of the parent floorplan $p(f)$. See an example in Fig~\ref{Two_sided_fig}.

\refstepcounter{subparentcase}\label{L_case2b}
\textbf{Case \thesubparentcase:} If Case~\ref{L_case2a} is not satisfied, then look on the endpoint of the inner height ($I_h$) other than the reflex vertex. If $I_h$ has any vertical line segment's endpoint coming from the top, then take the $T_w$ and it's corresponding $I_w$ towards the $W$ until both of them coincides with $W$. Here we are dragging two edges in width($W$) direction. So the child $f$ will be a \emph{``W-faced-one-sided''} child of $p(f)$. An example is given in Fig.~\ref{W-faced_one_sided_fig}.

\refstepcounter{subparentcase}\label{L_case2c}
\textbf{Case \thesubparentcase:} If Case~\ref{L_case2a} is not satisfied and $I_w$ has a horizontal line segment's endpoint coming from the left side, then drag $T_h$ and $I_h$ both towards the $H$ until it coincides with $H$. The child will be a \emph{``H-facced-one-sided''} child of the parent floorplan $p(f)$. See Fig.~\ref{H-faced_one_sided_fig}.

\refstepcounter{subparentcase}\label{L_case2d}
\textbf{Case \thesubparentcase:}  If both $I_h$ and $I_w$ have vertical and horizontal line segments from the top and from the left side, respectively. We will drag the $T_w$ toward $I_w$ until it comes on the level of $I_w$ and then drag the $T_h$ toward $H$ until $T_H$ coincides with $H$ and remove the $r_{lr}$. The child $f$ is classified as a \emph{``Both-faced-one-sided''} child of its parent floorplan $p(f)$ because $T_w$ and $T_h$ extend toward $W$ and $H$, respectively. For instance, see Fig.~\ref{Both-faced_one_sided_fig}.

\refstepcounter{subparentcase}\label{L_case2e}
\textbf{Case \thesubparentcase:} Suppose Cases~\ref{L_case2a}--\ref{L_case2d} all fail to remove the bottom-right room $r_{lr}$ while keeping every neighboring room either rectangular or $L$-shaped, yet $I_h$, $I_w$, or both contain a line segment endpoint (as in Cases~\ref{L_case2b}--\ref{L_case2d}). In this situation, we examine the edges $W$ and $H$ of $r_{lr}$. If $W$ does not lie on the outer wall of the floorplan, we first drag this interior edge $W$ toward its parallel inner edge $I_w$ until the two coincide, collapsing the protruding arm of $r_{lr}$ into a rectangle. We then drag the remaining inner edge $I_h$ toward its opposite outer edge $H$ until $r_{lr}$ vanishes completely. In this case, the child is a $W$-fallback child of its parent floorplan (see Fig.~\ref{W_fallback_fig}).

\refstepcounter{subparentcase}\label{L_case2f}
\textbf{Case \thesubparentcase:} Similarly, if Cases~\ref{L_case2a}--\ref{L_case2d} all fail to remove $r_{lr}$ while keeping every neighboring room rectangular or $L$-shaped, and $I_h$, $I_w$, or both contain a line segment endpoint (as in Cases~\ref{L_case2b}--\ref{L_case2d}), we examine the edges $W$ and $H$ of $r_{lr}$. If $H$ does not lie on the outer wall of the floorplan, we first drag this interior edge $H$ toward its parallel inner edge $I_h$ until the two coincide, collapsing the protruding arm of $r_{lr}$ into a rectangle. We then drag the remaining inner edge $I_w$ toward its opposite outer edge $W$ until $r_{lr}$ vanishes completely. In this case, the child is an $H$-fallback child of its parent floorplan (see Fig.~\ref{H_fallback_fig}).

\begin{figure}[p]
    \centering

    \includegraphics[
        width=\textwidth,
        height=0.95\textheight,
        keepaspectratio,
        trim=10bp 15bp 10bp 30bp,
        clip
    ]{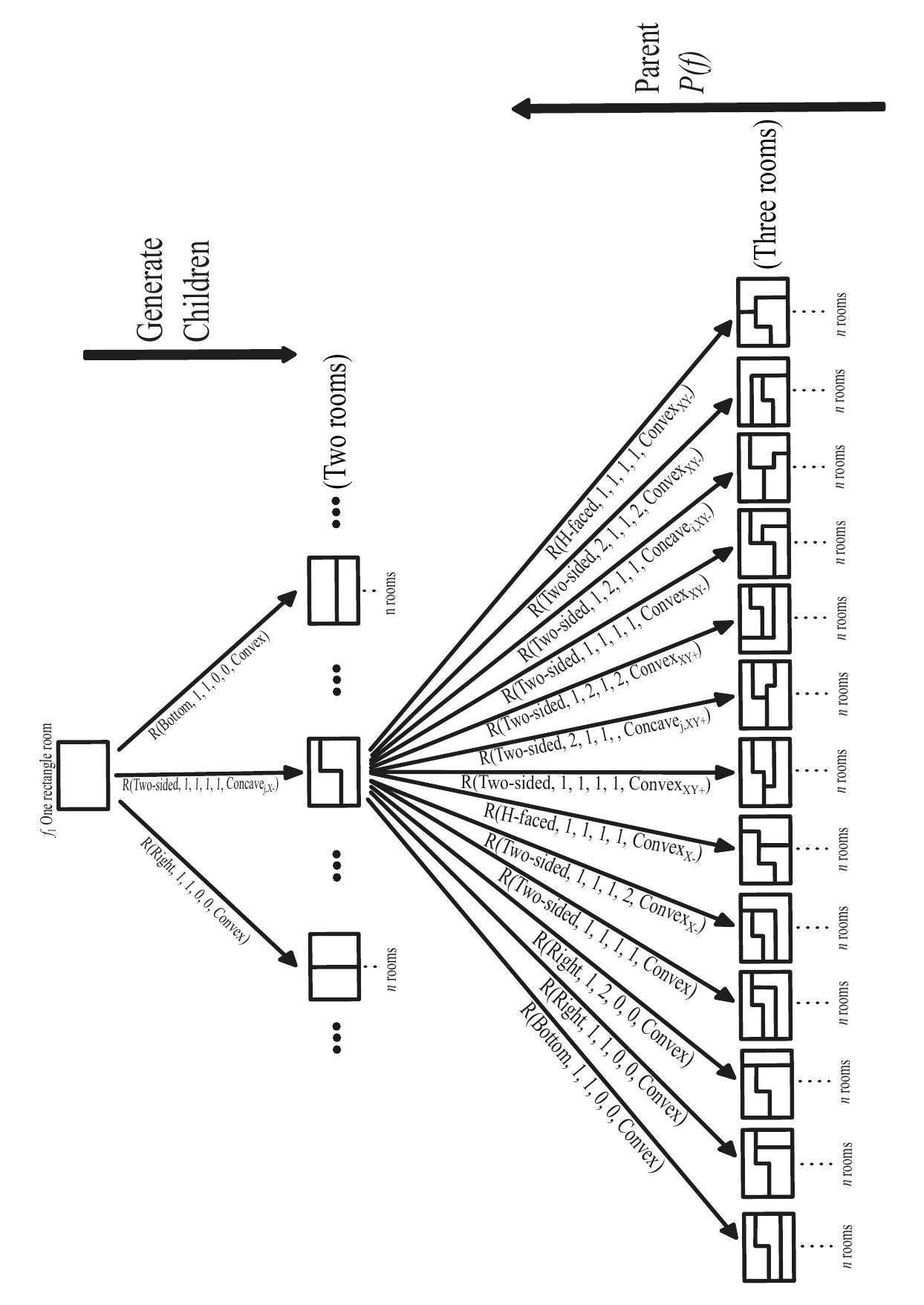}

    \caption{Family tree structure of $L$-shaped floorplan.}
    \label{Family_tree}

\end{figure}

Let $S_n$ denote the set of all admissible $L$-shaped floorplans with exactly $n$ rooms. By merging those removing sequence we can have \emph{the genealogical tree} $T_n$ of $S_n$ where every node is child of it's parent floorplan and each edge corresponds to each relation between some $f$ and $p(f)$. For instance, $T_3$ is shown in Fig.~\ref{Family_tree}, the first face is a rectangle-shaped room.

\begin{lemma}\label{lemma_unique_parent}
    Every $L$-shaped floorplan $f$ with $n > 1$ rooms has a unique parent floorplan $p(f)$ containing $n - 1$ rooms.
\end{lemma}

\begin{figure}[htbp]
    \centering
    \begin{subfigure}[t]{0.23\textwidth}
        \centering
        \includegraphics[height=1.85cm]{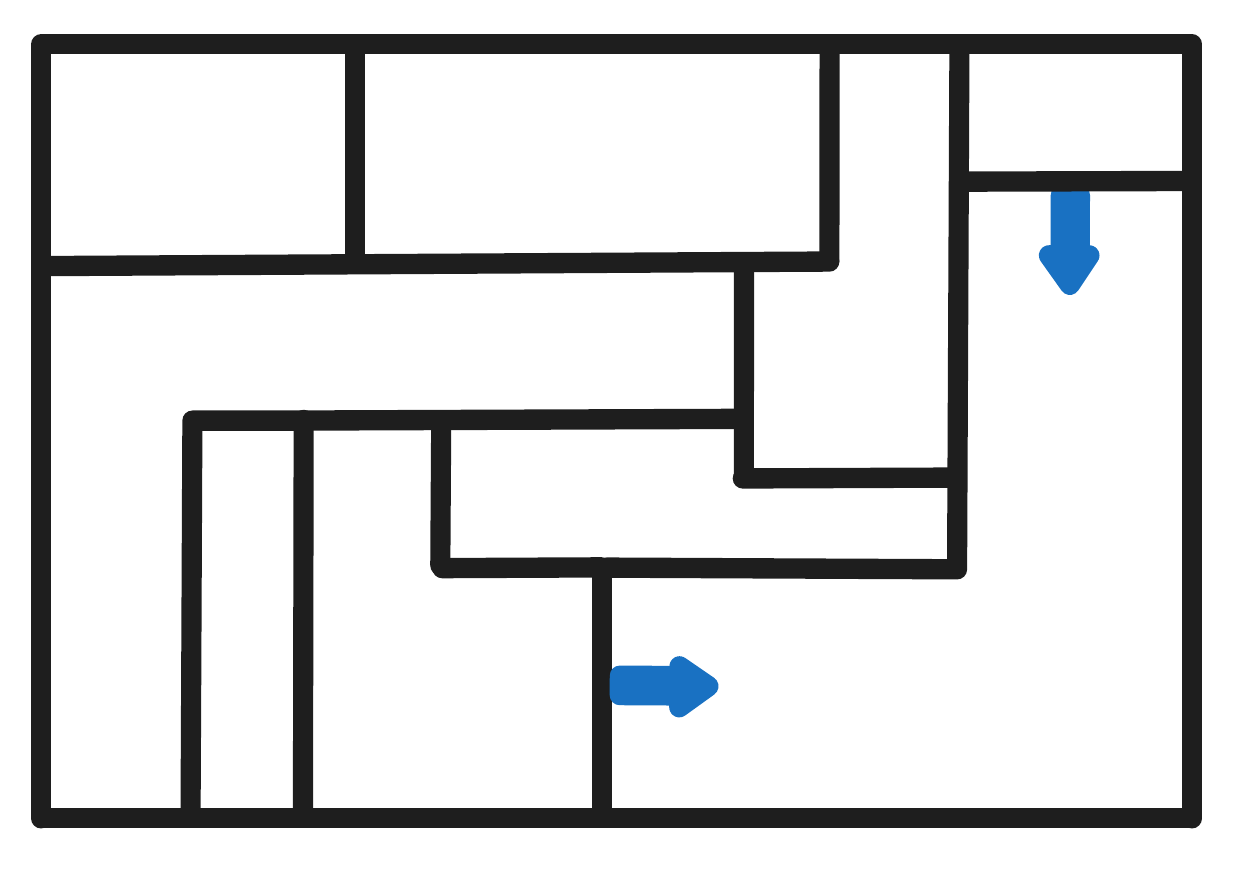}
        \caption{Step-1: Both-faced}
        \label{fig:proof1}
    \end{subfigure}\hfill
    \begin{subfigure}[t]{0.23\textwidth}
        \centering
        \includegraphics[height=1.85cm]{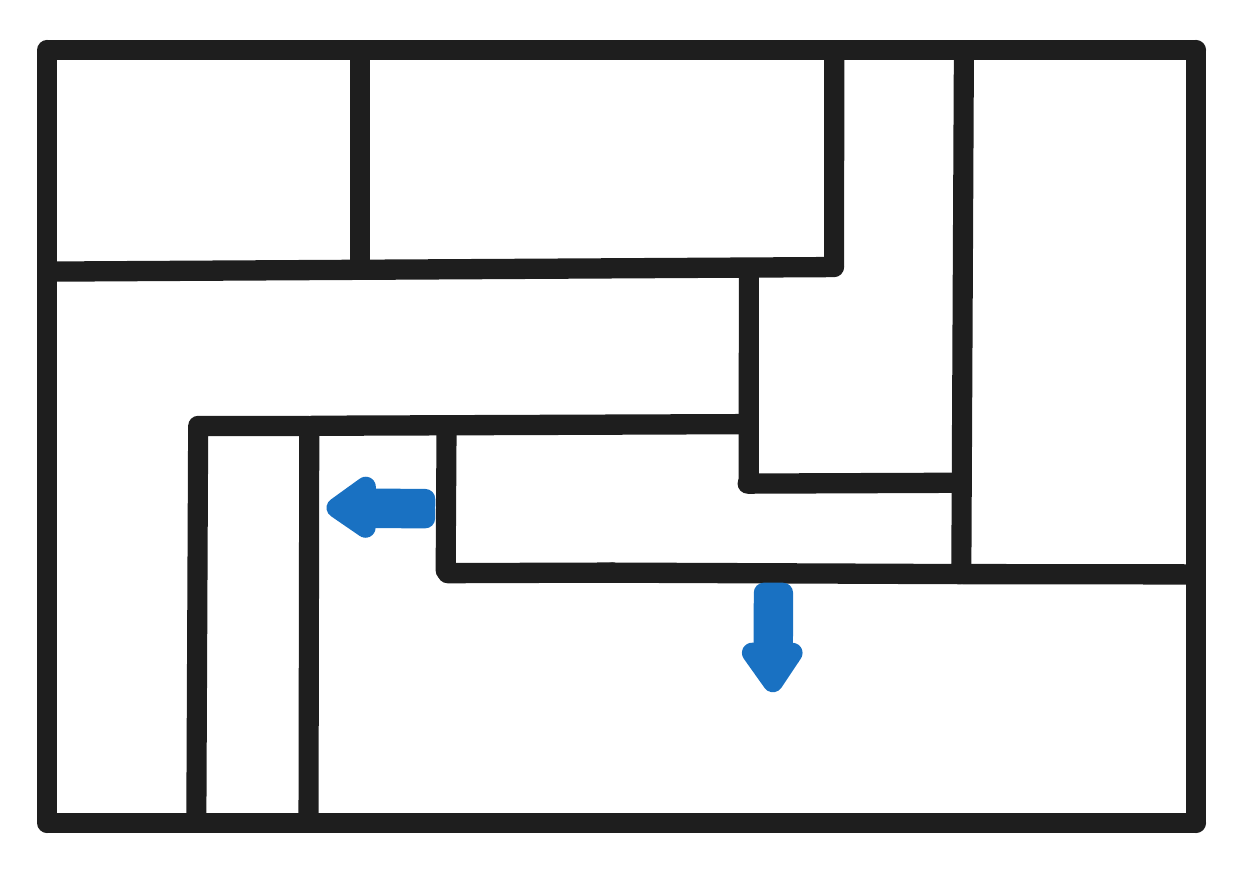}
        \caption{Step-2: Two-sided}
        \label{fig:proof2}
    \end{subfigure}\hfill
    \begin{subfigure}[t]{0.24\textwidth}
        \centering
        \includegraphics[height=1.85cm]{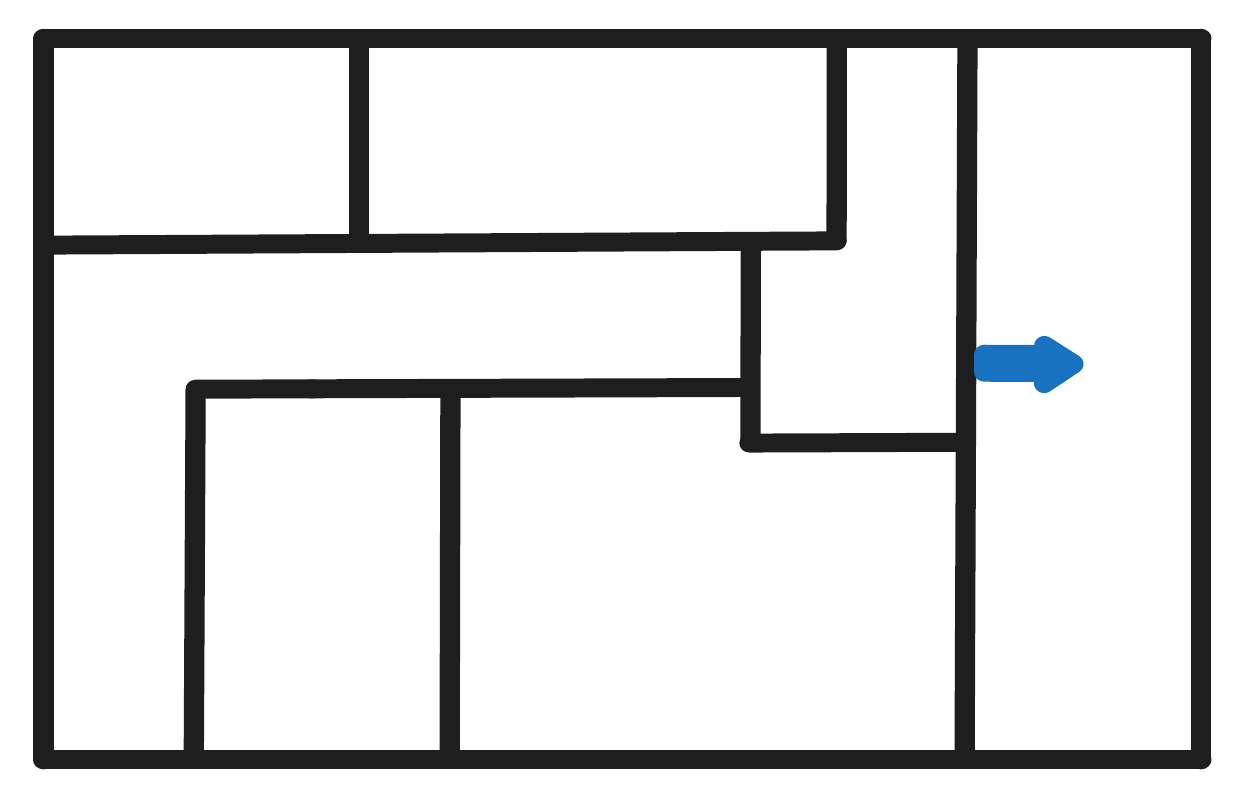}
        \caption{Step-3: Right-type}
        \label{fig:proof3}
    \end{subfigure}\hfill
    \begin{subfigure}[t]{0.26\textwidth}
        \centering
        \includegraphics[height=1.85cm]{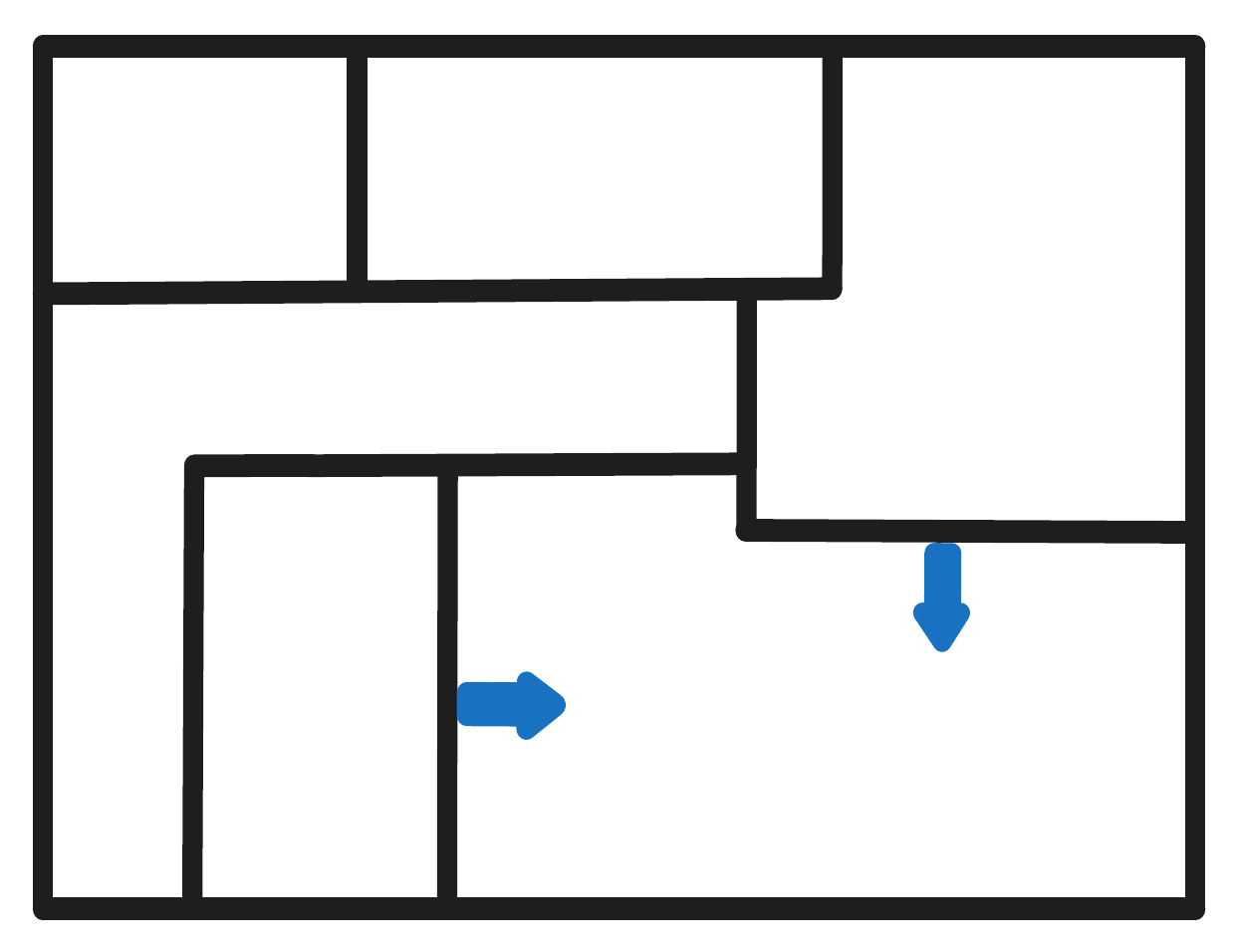}
        \caption{Step-4: H-fallback}
        \label{fig:proof4}
    \end{subfigure}

    \caption{Four removal sequences for a floorplan, with arrows showing the direction in which the edges move.}
    \label{fig:all_proofs}
\end{figure}

\begin{proof}
    For Cases~\ref{R_case1a} and~\ref{R_case1b}, the parent floorplan $p(f)$ is obtained by removing the lower-right corner room~\cite{Ref_15}, while Cases~\ref{L_case2a}--\ref{L_case2e} and Case~\ref{R_case1c} similarly remove one room while keeping all remaining rooms rectangular or $L$-shaped. Applying an improper rule violates this validity—for instance, in Fig.~\ref{fig:proof1}, using any rule other than the both-sided case produces a forbidden eight-sided room, and in Fig.~\ref{fig:proof4}, only the $H$-fallback case preserves valid room shapes. Potential overlaps are eliminated by our priority conditions: as in Fig.~\ref{fig:proof2}, the fallback rule supersedes the two-sided case if and only if $I_h$ contains a vertical segment endpoint or $I_w$ contains a horizontal segment endpoint of another room. Since these cases are mutually exclusive and exhaustive, exactly one reduction rule applies to $f$, ensuring a unique valid parent $p(f)$ with $n - 1$ rooms.
\end{proof}

\begin{lemma}\label{lemma_child_insertion}
    A floorplan $f$ is a child of a floorplan $f'$ (i.e., $p(f) = f'$) if and only if $f$ can be obtained from $f'$ by applying one of the defined child-insertion rules.
\end{lemma}

\begin{proof}
    If $f$ is a child of $f'$, then by Lemma~\ref{lemma_unique_parent}, $f'$ is obtained from $f$ by removing the lower-right corner room via a unique reduction rule. Since each child-insertion rule is the exact geometric inverse of its corresponding reduction rule, $f$ can be uniquely reconstructed from $f'$ by applying that inverse rule. Conversely, if $f$ is generated from $f'$ by applying a defined child-insertion rule, it inserts one valid lower-right corner room that satisfies the unique conditions of the corresponding reduction case; thus, applying the parent operation uniquely reverses the insertion, yielding $p(f) = f'$.
\end{proof}

\begin{lemma}\label{Lemma_no_two_case}
   Every $L$-shaped floorplan $f$ with $n > 1$ rooms is generated at most once (and hence exactly once) by the child-insertion rules across all $(n-1)$-room floorplans. In particular, even if the lower-right corner room of $f$ geometrically admits more than one removal case, only the child-insertion rule corresponding to the first applicable removal case in the priority sequence generates $f$ from $p(f)$.
\end{lemma}
\begin{proof}
Suppose, for the sake of contradiction, that an $L$-shaped floorplan $f$ is generated from two distinct parent floorplans $f'_1$ and $f'_2$ ($f'_1 \neq f'_2$) by applying the child-insertion rules. By Lemma~\ref{lemma_child_insertion}, this implies $p(f) = f'_1$ and $p(f) = f'_2$, contradicting Lemma~\ref{lemma_unique_parent}, which states that $p(f)$ is unique. Thus, $f$ can only be generated from its unique parent $f' = p(f)$. By construction, the fallback cases (Case~\ref{L_case2e} and Case~\ref{L_case2f}) are invoked only when all preceding standard removal cases fail, while the remaining cases have structural conditions, ensuring that at most one case is applicable to $f$. Moreover, within any single child-insertion case, distinct parameter choices yield distinct room adjacencies or reflex-corner placements, and hence topologically distinct floorplans. Therefore, every $L$-shaped floorplan $f$ with $n > 1$ rooms is generated at most once, and combining this with Lemmas~\ref{lemma_unique_parent} and~\ref{lemma_child_insertion}, it is generated exactly once.
\end{proof}

\begin{theorem}
    For any integer $n \ge 1$, the algorithm enumerates all floorplans in $S_n$ without duplication.
\end{theorem}

\begin{proof}
    By Lemma~\ref{lemma_unique_parent}, every floorplan $f \in S_n$ ($n > 1$) has a unique valid parent $p(f) \in S_{n-1}$. Repeatedly applying the parent operation reduces the number of rooms by one at each step until reaching the unique root floorplan with a single rectangle-shaped room; hence, the parent--child relation defines a rooted spanning tree (family tree) $T_n$ whose nodes at depth $n - 1$ correspond exactly to all floorplans in $S_n$. By Lemma~\ref{lemma_child_insertion}, applying our child-insertion rules to any node $f'$ in $T_n$ generates all and only the valid children of $f'$. Consequently, traversing $T_n$ from the root by recursively applying these rules visits every node at depth $n - 1$ exactly once, enumerating all floorplans in $S_n$ without duplication.
\end{proof}

\section{Algorithm}
\label{algosec}

\begin{figure}
    \centering
    \includegraphics[width=0.5\linewidth]{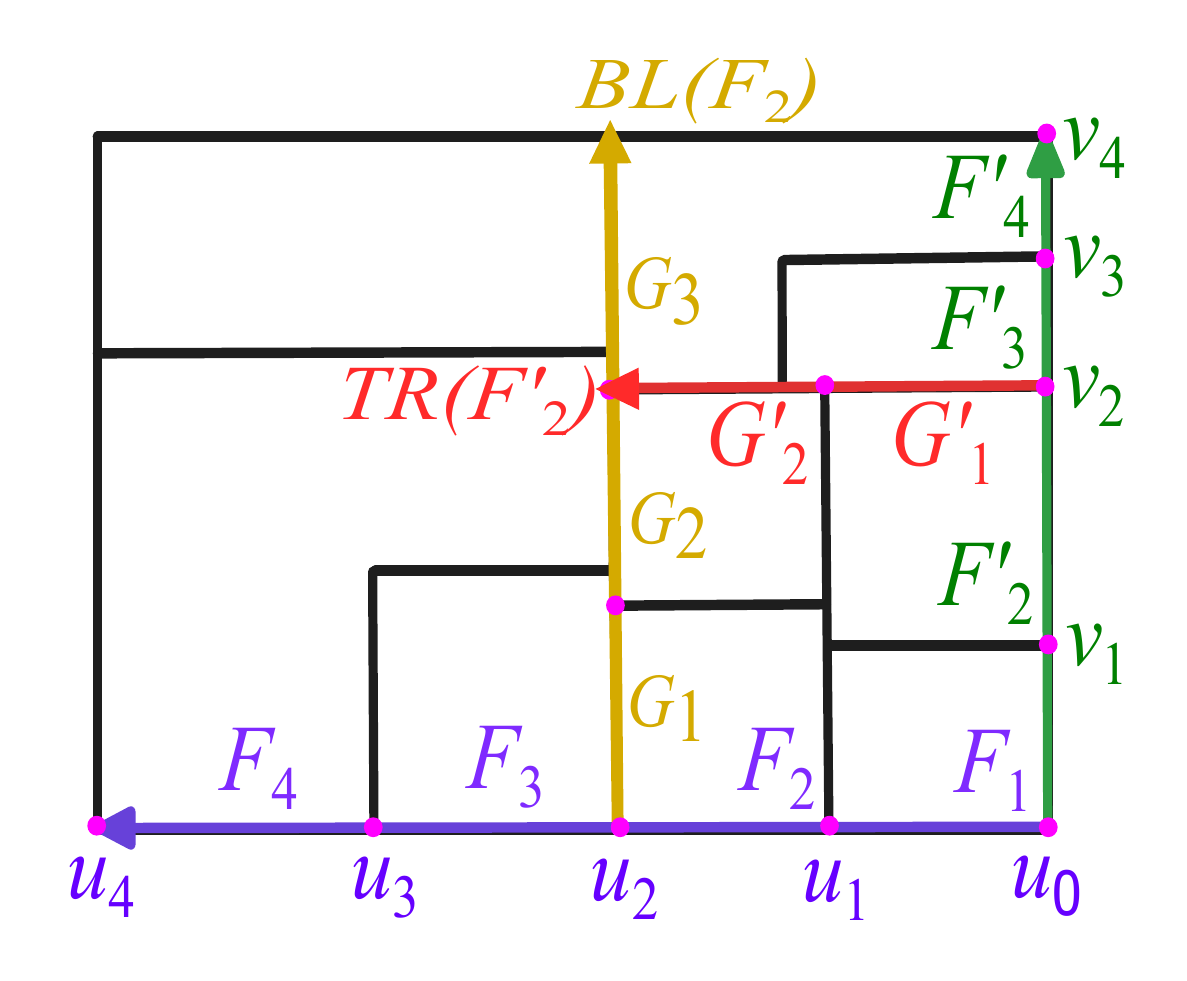}
    \caption{A $L$-shaped floorplan where $n=9$}
    \label{Notation_uv_fig}
\end{figure}

By reversing the removing procedure, we can construct $T_n$ efficiently given only an integer $n$. 
Let $S_n$ be the set of all $L$-shaped floorplans with at most $n$ rooms, and let $R \in S_n$ have at most $n - 1$ rooms. Along the bottom boundary $P_S$ (right to left), let $u_0, \dots, u_x$ be the vertical-segment endpoints and $F_1, \dots, F_x$ be the corresponding rooms with bottom-left corner $u_i$. Along the right boundary $P_E$ (bottom to top), let $v_0, \dots, v_y$ be the horizontal-segment endpoints and $F'_1, \dots, F'_y$ be the corresponding rooms with top-right corner $v_j$, where $F_1 = F'_1$ (Fig.~\ref{Notation_uv_fig}). For any room or edge $e$, let $n(e)$ and $w(e)$ denote its numbers of North and West neighbors (with $T_w, I_w$ and $T_h, I_h$ as the outer and inner shorter edges of an $L$-shaped room). Since a corner-touching convex insertion partitions neighbors only along the single active edge incident to that corner, we define $n_{\mathrm{r}}(F)$ (top-right North edge: $n(I_w(F))$ if $XY+$, $n(T_w(F))$ if $X-$, else $n(F)$) and $w_{\mathrm{b}}(F)$ (bottom-left West edge: $w(I_h(F))$ if $XY-$, $w(T_h(F))$ if $X-$, else $w(F)$). Similarly, along the maximal northward ray $\mathrm{BL}(F_i) \to \mathrm{N}$ (right-side rooms $G_1, \dots, G_{y_i}$, bottom to top) and its mirror westward ray $\mathrm{TR}(F'_j) \to \mathrm{W}$ (below-ray rooms $G'_1, \dots, G'_{x_j}$, right to left), we define $n_{\mathrm{l}}(G)$ ($n(I_w(G))$ if $X-$, $n(T_w(G))$ if $XY+$, $1$ if $XY-$ meets the ray on $I_h$, else $n(G)$) and $w_{\mathrm{t}}(G')$ ($w(I_h(G'))$ if $X-$, $w(T_h(G'))$ if $XY-$, $1$ if $XY+$ meets the ray on $I_w$, else $w(G')$). For concave insertions on an eligible boundary room $F$, we set $u_t(F) = 1 + n(I_w(F))$ and $u_l(F) = 1 + w(I_h(F))$ (so $u_t(\mathrm{Rect}) = u_l(\mathrm{Rect}) = 1$).

\sloppy
Each child of $R$ is uniquely denoted by $R(\mathrm{type}, U_t, U_l, i_w, i_h, \mathrm{mode})$, specifying (1) which of the nine canonical removal types applies to the newly inserted bottom-right room $r_{lr}$---three rectangular types ($\mathrm{Bottom}, \mathrm{Right}, \mathrm{Opt.Right}$) and six $L$-shaped types ($\mathrm{Two\text{-}sided}, \mathrm{W\text{-}faced}, \mathrm{H\text{-}faced}, \mathrm{Both\text{-}faced}, \mathrm{H\text{-}fallback}, \mathrm{W\text{-}fallback}$), (2) its upper-top and upper-left neighbor counts $U_t$ and $U_l$, (3) its inner-edge neighbor counts $i_w$ and $i_h$ ($0$ for rectangles), and (4) its convex/concave status and L-orientation ($X-, XY+, XY-$). For rectangular room insertion, each $F_i$ yields $w_{\mathrm{b}}(F_i)$ convex Bottom-type children, and each $F'_j$ yields $n_{\mathrm{r}}(F'_j)$ convex Right-type children plus one concave Optional-right-type child with $U_t = u_t(F'_j)$ whenever $F'_j \in \{\mathrm{Rect}, XY+\}$. For $L$-shaped room insertion, all children are partitioned into three disjoint orientation scenarios:

\smallskip
\newcounter{scenario}
\refstepcounter{scenario}\label{L_scenario_1}
\noindent\textbf{Scenario \thescenario:} Here we insert an $X-$ oriented $L$-shaped room $r_{lr}$. Over all boundary pairs $(F_i, F'_j)$, we generate all convex and eligible concave Two-sided children. For each right-boundary split $m$, we generate $H$-faced children (for example, if $F'_3 = XY+$ has $n(T_w)=n(I_w)=2$, then $n_{\mathrm{r}}(F'_3)=2$ and $u_t(F'_3)=3$ yield two convex children and one concave child) and read all valid Both-faced children directly from the $O(1)$-maintained list $\mathrm{bf\_list}(F'_m)$. For each bottom-boundary split $m$, we generate boundary $W$-faced children as well as interior $W$-faced children anchored at each West-edge vertex $v_q$ of $\mathrm{left\_seg}(F_m)$ with below-left room $L_q$.

\smallskip
\refstepcounter{scenario}\label{L_scenario_2}
\noindent\textbf{Scenario \thescenario:} Here we insert an $XY+$ oriented $L$-shaped room $r_{lr}$ along the northward ray $\mathrm{BL}(F_i) \to \mathrm{N}$. Walking the right side of the ray, every room $G_j$ yields convex Two-sided children, plus $w(G_j)$ concave cuts if $G_j = \mathrm{Rect}$ and one reflex cut if $G_j = X-$. On the left side of $\mathrm{BL}(F_m) \to \mathrm{N}$, we generate $W$-faced children (including eligible concave cuts and the reflex cut $\mathrm{Reflex}_{XY-}$) over East intervals below the ceiling $y_{W_1} = \mathrm{top}(F_{m+1})$, stopping early as soon as $\mathrm{bot}(r) \ge y_{W_1}$, and then read all $H$-fallback children directly from $\mathrm{fb\_list}(\mathrm{wall}(\mathrm{BL}(F_m)))$.

\smallskip
\refstepcounter{scenario}\label{L_scenario_3}
\noindent\textbf{Scenario \thescenario:} Here we insert an $XY-$ oriented $L$-shaped room $r_{lr}$ along the westward ray $\mathrm{TR}(F'_j) \to \mathrm{W}$ by executing the exact anti-diagonal mirror of Scenario~\ref{L_scenario_2}: Two-sided children are generated below the ray (with $n(G'_i)$ concave cuts when $G'_i = \mathrm{Rect}$), $H$-faced children are generated above the ray with ceiling early-stop at the first North edge, and $W$-fallback children are read directly from the horizontal $\mathrm{fb\_list}(\mathrm{wall}(\mathrm{TR}(F'_m)))$.

\smallskip
By maintaining each room's orientation, split-edge counts, and the doubly-linked lists $\mathrm{fb\_list}(S)$ and $\mathrm{bf\_list}(F'_m)$ incrementally in $O(1)$ time per local update, every child is generated via a constant-size diff without fruitless scans, so all $k$ children of $R$ are enumerated in $O(k)$ time. Traversing $T_n$ recursively from $R_1$ (Fig.~\ref{Family_tree}) using the odd/even-depth output rule (pre-order at even depth, post-order at odd depth, and immediate output at leaves) crosses at most three tree edges between any two consecutive outputs, achieving $O(1)$ time per floorplan in $O(n)$ space along the root-to-current path. We now present our enumeration procedure below.

\sloppy
\begingroup
\setlength{\parindent}{0pt}
\setlength{\parskip}{0.8pt}
\footnotesize
\emergencystretch=2.5em
\raggedright

\medskip
\noindent\hrule height 0.8pt
\smallskip
\refstepcounter{myalg}\label{alg:find-children}
\noindent\textbf{Algorithm \themyalg} \proc{find-all-child-floorplans}$(R, n)$
\smallskip
\hrule height 0.4pt
\smallskip

\algbegin{Procedure}{\proc{find-all-child-floorplans}$(R, n)$}

\algline{0}{\kw{if} $\vert{}R\vert{}$ is even \kw{then} Output $R$ \cmt{pre-order diff}; \kw{if} $\vert{}R\vert{} = n$ \kw{then} \{\kw{if} $\vert{}R\vert{}$ is odd \kw{then} Output $R$; \kw{return}\}}
\algline{0}{Let $F_1, \dots, F_x$ (bottom boundary, right to left) and $F'_1, \dots, F'_y$ (right boundary, bottom to top) be the outer-boundary rooms of $R$.}
\algline{0}{\cmt{Signature $R(\mathrm{type}, U_t, U_l, i_w, i_h, \mathrm{mode})$; concave counts $u_t(F) = 1 + n(I_w(F))$, $u_l(F) = 1 + w(I_h(F))$ with $n(I_w(\mathrm{Rect})) = w(I_h(\mathrm{Rect})) = 0$ (so $u_t(\mathrm{Rect}) = u_l(\mathrm{Rect}) = 1$). Active-edge counts: $n_{\mathrm{r}}(F) = n(I_w(F))$ if $XY+$, $n(T_w(F))$ if $X-$, else $n(F)$; $w_{\mathrm{b}}(F) = w(I_h(F))$ if $XY-$, $w(T_h(F))$ if $X-$, else $w(F)$; $n_{\mathrm{l}}(G) = n(I_w(G))$ if $X-$, $n(T_w(G))$ if $XY+$, $1$ if $XY-$ on $I_h$, else $n(G)$; $w_{\mathrm{t}}(G') = w(I_h(G'))$ if $X-$, $w(T_h(G'))$ if $XY-$, $1$ if $XY+$ on $I_w$, else $w(G')$. $\mathrm{fb\_list}(S)$ is the $O(1)$-maintained doubly-linked list of $L$-blocked fallback candidates on maximal wall $S$; $\mathrm{bf\_list}(F'_m)$ is the $O(1)$-maintained doubly-linked list of valid Both-faced $X-$ tuples $(u, k, h)$ on the top edge of $F'_m$ where Cases~1A--1C fail.}}

\algsec{Part 1: Rectangular Child Room Insertion ($i_w = 0, i_h = 0$)}
\algline{0}{\kw{for} $i = 1$ \kw{to} $x$ \kw{do} \cmt{1(a) Bottom-type}}
\algline{1}{\kw{for} $k = 1$ \kw{to} $w_{\mathrm{b}}(F_i)$ \kw{do} \proc{find-all-child-floorplans}$(R(\mathrm{Bottom}, i, k, 0, 0, \mathrm{Convex}), n)$}
\algline{0}{\kw{for} $j = 1$ \kw{to} $y$ \kw{do} \cmt{1(b) Right-type and 1(c) Optional-right-type}}
\algline{1}{\kw{for} $l = 1$ \kw{to} $n_{\mathrm{r}}(F'_j)$ \kw{do} \proc{find-all-child-floorplans}$(R(\mathrm{Right}, l, j, 0, 0, \mathrm{Convex}), n)$}
\algline{1}{\kw{if} $F'_j \in \{\mathrm{Rect}, XY+\}$ \kw{then} \proc{find-all-child-floorplans}$(R(\mathrm{Opt.Right}, u_t(F'_j), j, 0, 0, \mathrm{Concave}_j), n)$}

\algsec{Part 2: $L$-Shaped Child Room Insertion --- Case 1 ($X-$)}
\algline{0}{\kw{for} $i = 1$ \kw{to} $x$ \kw{do} \cmt{1A. Two-sided $X-$}}
\algline{1}{\kw{for} $j = 1$ \kw{to} $y$ \kw{do}}
\algline{2}{\kw{for} $k = 1$ \kw{to} $w_{\mathrm{b}}(F_i)$ \kw{do} \kw{for} $l = 1$ \kw{to} $n_{\mathrm{r}}(F'_j)$ \kw{do} \proc{find-all-child-floorplans}$(R(\mathrm{Two\text{-}sided}, l, k, i, j, \mathrm{Convex}_{X-}), n)$}
\algline{2}{\kw{if} $F'_j \in \{\mathrm{Rect}, XY+\}$ \kw{then} \kw{for} $k = 1$ \kw{to} $w_{\mathrm{b}}(F_i)$ \kw{do} \proc{find-all-child-floorplans}$(R(\mathrm{Two\text{-}sided}, u_t(F'_j), k, i, j, \mathrm{Concave}_{j, X-}), n)$}
\algline{2}{\kw{if} $F_i \in \{\mathrm{Rect}, XY-\}$ \kw{then} \kw{for} $l = 1$ \kw{to} $n_{\mathrm{r}}(F'_j)$ \kw{do} \proc{find-all-child-floorplans}$(R(\mathrm{Two\text{-}sided}, l, u_l(F_i), i, j, \mathrm{Concave}_{i, X-}), n)$}
\algline{2}{\kw{if} $F_i \in \{\mathrm{Rect}, XY-\} \land F'_j \in \{\mathrm{Rect}, XY+\} \land F_i \neq F'_j$ \kw{then} \proc{find-all-child-floorplans}$(R(\mathrm{Two\text{-}sided}, u_t(F'_j), u_l(F_i), i, j, \mathrm{Concave}_{ij, X-}), n)$}
\algline{0}{\kw{for} $m = 1$ \kw{to} $y - 1$ \kw{do} \cmt{1B. $H$-faced and 1D. Both-faced $X-$; $m$ splits right boundary between $F'_m, F'_{m+1}$}}
\algline{1}{\kw{for} $j = m + 1$ \kw{to} $y$ \kw{do} \kw{for} $k = 1$ \kw{to} $n_{\mathrm{r}}(F'_m)$ \kw{do} \cmt{1B. $H$-faced $X-$}}
\algline{2}{\kw{for} $l = 1$ \kw{to} $n_{\mathrm{r}}(F'_j)$ \kw{do} \proc{find-all-child-floorplans}$(R(\mathrm{H\text{-}faced}, l, m, k, j - m, \mathrm{Convex}_{X-}), n)$}
\algline{2}{\kw{if} $F'_j \in \{\mathrm{Rect}, XY+\}$ \kw{then} \proc{find-all-child-floorplans}$(R(\mathrm{H\text{-}faced}, u_t(F'_j), m, k, j - m, \mathrm{Concave}_{j, X-}), n)$}
\algline{1}{\kw{for each} $(u, k, h) \in \mathrm{bf\_list}(F'_m)$ \kw{do} \cmt{1D. Both-faced $X-$ ($T_w \to I_w$, $T_h \to H$) in $O(1)$ per child}}
\algline{2}{\proc{find-all-child-floorplans}$(R(\mathrm{Both\text{-}faced}, u, m, k, h, \mathrm{Convex}_{X-}), n)$}
\algline{0}{\kw{for} $m = 1$ \kw{to} $x - 1$ \kw{do} \cmt{1C. $W$-faced $X-$; $m$ splits bottom boundary between $F_m, F_{m+1}$}}
\algline{1}{\kw{for} $i = m + 1$ \kw{to} $x$ \kw{do} \kw{for} $l = 1$ \kw{to} $w_{\mathrm{b}}(F_m)$ \kw{do}}
\algline{2}{\kw{for} $k = 1$ \kw{to} $w_{\mathrm{b}}(F_i)$ \kw{do} \proc{find-all-child-floorplans}$(R(\mathrm{W\text{-}faced}, m, k, i - m, l, \mathrm{Convex}_{X-}), n)$}
\algline{2}{\kw{if} $F_i \in \{\mathrm{Rect}, XY-\}$ \kw{then} \proc{find-all-child-floorplans}$(R(\mathrm{W\text{-}faced}, m, u_l(F_i), i - m, l, \mathrm{Concave}_{i, X-}), n)$}
\algline{1}{\kw{for each} West-edge vertex $v_q$ ($q = 1, \dots, w_{\mathrm{b}}(F_m) - 1$) on $\mathrm{left\_seg}(F_m)$ with below-left room $L_q$ \kw{do} \cmt{interior $W$-faced $X-$}}
\algline{2}{\kw{for} $k = 1$ \kw{to} $n_{\mathrm{r}}(L_q)$ \kw{do} \kw{for} $l = q + 1$ \kw{to} $w_{\mathrm{b}}(F_m)$ \kw{do} \proc{find-all-child-floorplans}$(R(\mathrm{W\text{-}faced}, m, q, k, l - q, \mathrm{Convex}_{X-}), n)$}

\algsec{Part 2: $L$-Shaped Child Room Insertion --- Case 2 ($XY+$)}
\algline{0}{\kw{for} $i = 1$ \kw{to} $x$ \kw{do} \cmt{2A. Two-sided $XY+$ ($I_h \to H$, $I_w \to W$); every $G_j$ on $\mathrm{BL}(F_i) \to \mathrm{N}$ emits $\ge 1$ child in $O(1)$}}
\algline{1}{Walk rooms $G_1, G_2, \dots, G_{y_i}$ on the right side of $\mathrm{BL}(F_i) \to \mathrm{N}$ (bottom to top); \kw{for} $j = 1$ \kw{to} $y_i$ \kw{do}}
\algline{2}{\kw{for} $l = 1$ \kw{to} $n_{\mathrm{l}}(G_j)$ \kw{do} \proc{find-all-child-floorplans}$(R(\mathrm{Two\text{-}sided}, l, w_H, i, j, \mathrm{Convex}_{XY+}), n)$}
\algline{2}{\kw{if} $G_j = \mathrm{Rect}$ \kw{then} \kw{for} $k = 1$ \kw{to} $w(G_j)$ \kw{do} \proc{find-all-child-floorplans}$(R(\mathrm{Two\text{-}sided}, 1, u_l, i, j, \mathrm{Concave}_{j, XY+}), n)$}
\algline{2}{\kw{else if} $G_j = X-$ \kw{then} \proc{find-all-child-floorplans}$(R(\mathrm{Two\text{-}sided}, u_t(G_j), w_H, i, j, \mathrm{Concave}_{j, XY+}), n)$}
\algline{0}{\kw{for} $m = 1$ \kw{to} $x - 1$ \kw{do} \cmt{2B. $W$-faced and $H$-fallback $XY+$ ($x \ge 2$); $y_{W_1} = \mathrm{top}(F_{m+1})$ on $\mathrm{BL}(F_m) \to \mathrm{N}$}}
\algline{1}{\kw{for} $i = m + 1$ \kw{to} $x$ \kw{do} \kw{for each} East interval $r$ on $\mathrm{BL}(F_m) \to \mathrm{N}$ (bottom to top) \kw{do}}
\algline{2}{\kw{if} $\mathrm{bot}(r) \ge y_{W_1}$ \kw{then} \kw{break} \cmt{early-stop at ceiling $y_{W_1}$}}
\algline{2}{\kw{for} $k = 1$ \kw{to} $w_{\mathrm{b}}(F_i)$ \kw{do} \proc{find-all-child-floorplans}$(R(\mathrm{W\text{-}faced}, i - m, k, m, r, \mathrm{Convex}_{XY+}), n)$}
\algline{2}{\kw{if} $F_i \in \{\mathrm{Rect}, XY-\}$ \kw{then} \proc{find-all-child-floorplans}$(R(\mathrm{W\text{-}faced}, i - m, u_l(F_i), m, r, \mathrm{Concave}_{i, XY+}), n)$}
\algline{2}{\kw{if} $F_i = XY-$ \kw{then} \proc{find-all-child-floorplans}$(R(\mathrm{W\text{-}faced}, i - m, w_{\mathrm{ref}}, m, r, \mathrm{Reflex}_{XY-}), n)$}
\algline{1}{\kw{for each} $(tw_r, l) \in \mathrm{fb\_list}(\mathrm{wall}(\mathrm{BL}(F_m)))$ \kw{do} \cmt{$H$-fallback (drag $H \to I_h$, then $I_w \to W$) in $O(1)$ per child}}
\algline{2}{\proc{find-all-child-floorplans}$(R(\mathrm{H\text{-}fallback}, l, r_L, m, r_R, \mathrm{Convex}_{XY+}), n)$}

\algsec{Part 2: $L$-Shaped Child Room Insertion --- Case 3 ($XY-$)}
\algline{0}{Execute the exact anti-diagonal mirror of Case~2 (including the 3B ceiling early-stop and per-wall horizontal $\mathrm{fb\_list}$), swapping bottom/right, $F_i \leftrightarrow F'_j$, $G_j \leftrightarrow G'_i$, $w \leftrightarrow n$, $w_{\mathrm{b}} \leftrightarrow n_{\mathrm{r}}$, $n_{\mathrm{l}} \leftrightarrow w_{\mathrm{t}}$, $U_t \leftrightarrow U_l$, $u_t \leftrightarrow u_l$, $i_w \leftrightarrow i_h$, $XY+ \leftrightarrow XY-$, $\mathrm{W\text{-}faced} \leftrightarrow \mathrm{H\text{-}faced}$, $\mathrm{H\text{-}fallback} \leftrightarrow \mathrm{W\text{-}fallback}$, using 3A concave counts $l = 1 \dots n(G'_i)$ for $G'_i = \mathrm{Rect}$ and $G'_i = X-$ ($\mathrm{Concave}_{i, XY-}$), 3B ceiling strictly right of the first North edge on $\mathrm{TR}(F'_m) \to \mathrm{W}$, 3B concave eligibility $F'_j \in \{\mathrm{Rect}, XY+\}$ ($\mathrm{Concave}_{j, XY-}$, plus $\mathrm{Reflex}_{XY+}$), and $W$-fallback (drag $W \to I_w$, then $I_h \to H$) when standard removals fail.}
\algline{0}{\kw{if} $\vert{}R\vert{}$ is odd \kw{then} Output $R$ \cmt{post-order diff for $O(1)$ worst-case delay}}

\algend

\smallskip
\hrule height 0.8pt

\medskip
\noindent\hrule height 0.8pt
\smallskip
\refstepcounter{myalg}\label{alg:find-all}
\noindent\textbf{Algorithm \themyalg} \proc{find-all-floorplans}$(n)$
\smallskip
\hrule height 0.4pt
\smallskip

\algbegin{Algorithm}{\proc{find-all-floorplans}$(n)$}
\algline{0}{\proc{find-all-child-floorplans}$(R_1, n)$ \cmt{$R_1$ is the single-room floorplan.}}
\algend

\smallskip
\hrule height 0.8pt
\medskip
\endgroup

\begin{theorem}\label{theorem1}
The algorithm takes $O(n)$ spaces and runs in $O(f(n))$ time, where $f(n)$ is the number of $L$-shaped floorplans with at most $n$ rooms and for each floorplan to output the difference from the previous floorplan it takes $O(1)$ time.
\end{theorem}

\begin{proof}
    Given a based floorplan $R$, we can insert a room in $O(1)$ time. For finding $k$ child floorplans we need $O(k)$ time. The computation time for each edge of the tree, our algorithm takes only a constant time. In our algorithm, every loop avoids fruitless scans, emits at least one child per iteration, early stopping quits idle ceiling searches immediately, and Both-faced (Case~\ref{L_case2d}) and fallback (Case~\ref{L_case2e}) candidates are read directly from $O(1)$-maintained doubly-linked lists ($\mathrm{bf\_list}$ and $\mathrm{fb\_list}$). Thus, each node with $k$ children takes $O(k+1)$ time, and summing over all $f(n)$ nodes of $T_n$ yields $O(f(n))$ total time. Moreover, by outputting even-depth floorplans in pre-order, odd-depth floorplans in post-order, and leaves immediately, at most three edges of $T_n$ are traversed between any two consecutive outputs, so outputting the constant-size difference from the previous floorplan takes $O(1)$ time per floorplan. Instead of storing the entire tree$T_n$, we maintain the current floorplan in a planner, doubly-connected-edge-list (DCEL). For keeping current floorplan, each room’s orientation, each room's split-edge counts, doubly-linked-list, doing the recursion and local undo stacks taken space is $O(n)$. Thus the algorithm needs total $O(n)$ spaces.
\end{proof}

\subsection{Safety Algorithm}

An \emph{escape path} of a room $r$ is a non-repeating sequence of rooms from any point in room $r$ to an \emph{exit room} $r_{exit}$ that has at least one outer wall. An \emph{SE-escape path} is an escape path that traverses only southward or eastward. \emph{NE-}, \emph{NW-}, and \emph{SW-escape paths} are defined analogously. Restricting movement to a single cardinal direction is overly limiting because a single obstacle room completely blocks the exit, whereas allowing movement in two orthogonal directions (such as south or east) enables a flexible yet simple monotone escape path around obstacle rooms. The \emph{escape number} $e$ of a path is the total number of walls it crosses, excluding the outer wall. The escape number of a room $r$, denoted by $esn_r$, is the minimum escape number among the four directional ($SE-$, $NE-$, $NW-$, and $SW-$) escape paths from $r$. The escape number of a floorplan $f$, denoted by $esn(f)$, is the maximum escape number among all rooms in the floorplan. If $esn(f) = 0$, then every room in the floorplan has at least one outer wall. A room $r$ is \emph{south-critical} if and only if $esn_r = e$ and the exit room of every $e$-crossing escape path from $r$ has only its south wall on the outer wall. If the lower-right corner room is the exit room $r_{exit}$ of an escape path from a room $r$, then $r$ cannot be south-critical, because $r_{exit}$ has both its south and east walls on the outer wall. An exit room of a minimum-crossing path from a south-critical room is a \emph{south-critical target}. Similarly, we define \emph{east-}, \emph{north-}, and \emph{west-critical} rooms, as well as \emph{east-}, \emph{north-}, and \emph{west-critical targets}. For two given positive integer number $e$ and $n$, we make an algorithm where it will return all the possible $L$-shaped floorplans with $n$ rooms and the escape number will be at most $e$. 

For two positive integers $n$ and $e$, let $S^e_n$ be the set of floorplans with exactly $n$ rooms and an escape number of at most $e$, and let $T_n$ be the canonical family tree containing every admissible floorplan with at most $n$ rooms. Unlike the purely rectangular setting, inserting an $L$-shaped room via an $XY+$ or $XY-$ operation along an existing maximal ray can decrease the escape number of interior rooms, while cutting an $L$-shaped room's contact with the outer boundary can increase its escape number by more than one. Consequently, a valid floorplan $f \in S^e_n$ may have an ancestor $f_a \in T_n$ with $\mathrm{esn}(f_a) > e$, so discarding every intermediate floorplan with $\mathrm{esn}(f) > e$ would miss valid floorplans in $S^e_n$.

For a given floorplan $f \in T_n$, a naive enumeration approach would involve (1) generating every possible child floorplan $f_c$ in $T_n$ down to size $n$, (2) verifying whether $\mathrm{esn}(f_c) \leq e$ only at the leaves, and (3) discarding all invalid floorplans. However, such a generate-and-test strategy explores large dead-end subtrees and is computationally inefficient. Instead, we design a safe ray-lookahead enumeration algorithm (Algorithm~\ref{algorithm-3}) that evaluates exact directional escape numbers at each node, retains potentially rescuable intermediate floorplans, and safely prunes any intermediate floorplan $f \in T_n$ that contains a violating room with no rescuing ray (and therefore can never yield a descendant in $S^e_n$).

Given a floorplan \(f \in T_n\) with at most \(n\) rooms, we first compute the exact escape number \(\mathrm{esn}(r)\) of every room \(r \in f\) across the four monotone two-side directional quadrants (\({SE, NE, NW, SW}\)) via multi-source breadth-first search from all outer-boundary rooms (Algorithm~\ref{algorithm_bfs}), and define the violating room set
\(
    B(f) = \{ r \in f : \mathrm{esn}(r) > e \}.
\)
Every candidate child \(f_c\) must satisfy the geometric restrictions of the model (all rooms rectangular or $L$-shaped) and have \(f\) as its canonical parent \(p(f_c) = f\). Each child operation increases the number of rooms by exactly one. We consider the following cases.

\medskip
\noindent
\newcounter{algocase}
\newcounter{subalgocase}[algocase]
\refstepcounter{algocase}
\label{algo_case1}
\textbf{Case \thealgocase: \(f\) has exactly \(n\) rooms.}

We output \(f\) as a valid floorplan in \(S^e_n\) if and only if \(B(f) = \emptyset\) (equivalently, \(\mathrm{esn}(f) \leq e\)), and we generate no child floorplans.

\medskip
\noindent
\refstepcounter{algocase}
\label{algo_case2}
\textbf{Case \thealgocase: \(f\) has fewer than \(n\) rooms.}

Let \(k = n - |f| \geq 1\) denote the remaining room budget. Candidate children are generated using the prescribed Case~\ref{R_case1a}, Case~\ref{R_case1b}, Case~\ref{R_case1c}, Case~\ref{L_case2a}, Case~\ref{L_case2b}, Case~\ref{L_case2c}, Case~\ref{L_case2d}, Case~\ref{L_case2e}, and Case~\ref{L_case2f} operations. For operations involving $L$-shaped rooms, every admissible orientation is considered. A candidate \(f_c\) is treated as a child of \(f\) only if \(p(f_c) = f\), and each canonical child is considered exactly once.

The escape-number constraint is handled according to whether \(B(f)\) is empty or non-empty.

\medskip
\noindent
\renewcommand{\thesubalgocase}{\thealgocase(\alph{subalgocase})}
\refstepcounter{subalgocase}\label{algo_case2a}
\textbf{Case \thesubalgocase: \(B(f) = \emptyset\) (Normal Mode: \(\mathrm{esn}(f) \leq e\)).}

Every room in \(f\) currently satisfies the escape-number bound. Because a child floorplan \(f_c\) with temporarily violating rooms may still be rescued by a later $L$-shaped insertion, no candidate child is rejected at \(f\); we generate all canonical child floorplans \(f_c\) of \(f\) in \(T_n\) and recurse on each of them.

\medskip
\noindent
\refstepcounter{subalgocase}\label{algo_case2b}
\textbf{Case \thesubalgocase: \(B(f) \neq \emptyset\) (Rescue Lookahead Mode: \(\mathrm{esn}(f) > e\)).}

At least one room in \(f\) currently violates the escape-number bound. To determine whether \(f\) can still lead to a valid descendant in \(S^e_n\), we invoke Algorithm~\ref{algorithm_finding}, which collects the set \(\mathcal{M}(f)\) of all existing maximal rays originating from the south and east outer boundaries: every maximal vertical ray directed northward from the bottom-left corner of a south-boundary room (\(\mathrm{BL}(F_i) \to \mathrm{N}\), usable by \(XY+\) insertions) and every maximal horizontal ray directed westward from the top-right corner of an east-boundary room (\(\mathrm{TR}(F'_j) \to \mathrm{W}\), usable by \(XY-\) insertions). For each ray \(S \in \mathcal{M}(f)\), let \(A(S)\) denote the set of rooms adjacent to \(S\) (including the room bordering the terminating endpoint of \(S\) on the insertion side).

A ray \(S \in \mathcal{M}(f)\) is called a \emph{rescuing ray} for a violating room \(r \in B(f)\) if there exists an allowed monotone directional path (in one of the four quadrants \({SE, NE, NW, SW}\)) from \(r\) to some room in \(A(S)\) crossing at most \(e - 1\) walls; inserting an outer-boundary-touching \(XY+\) or \(XY-\) room along \(S\) then allows \(r\) to reach the outer boundary in at most \((e - 1) + 1 = e\) wall crossings. Let \(\mathcal{M}(r) \subseteq \mathcal{M}(f)\) be the set of rescuing rays for \(r\). We define
\[
    \mathcal{M}_{\mathrm{rescue}}(f) =
    \begin{cases}
        \emptyset, & \text{if } \mathcal{M}(r) = \emptyset \text{ for some } r \in B(f), \\[4pt]
        \displaystyle\bigcup_{r \in B(f)} \mathcal{M}(r), & \text{otherwise.}
    \end{cases}
\]

In this case we have three scenarios.

\medskip
\noindent
\newcounter{rLscenario}
\newcounter{subrLscenario}[rLscenario]
\renewcommand{\thesubrLscenario}{\therLscenario(\alph{subrLscenario})}
\refstepcounter{rLscenario}
\label{escape_scenario1}
\textbf{Scenario \therLscenario:} \(\mathcal{M}_{\mathrm{rescue}}(f) = \emptyset\) (Safe Prune).

There exists at least one violating room \(r \in B(f)\) with no rescuing ray in \(\mathcal{M}(f)\). Because none of the prescribed child operations (Case~\ref{R_case1a}--\ref{L_case2e}) can pierce through an existing perpendicular wall to create a new maximal ray beyond a blocking boundary, no sequence of subsequent insertions can ever reduce \(\mathrm{esn}(r)\) to at most \(e\). Therefore, we immediately prune \(f\) and generate no child floorplans.

\medskip
\noindent
\refstepcounter{rLscenario}
\label{escape_scenario2}
\textbf{Scenario \therLscenario:} \(\mathcal{M}_{\mathrm{rescue}}(f) \neq \emptyset\) and \(k = n - |f| = 1\) (Ray-Only Rescue Mode).

Only one room insertion remains before reaching size \(n\). Any child operation that does not insert an \(XY+\) or \(XY-\) room along a rescuing ray in \(\mathcal{M}_{\mathrm{rescue}}(f)\) cannot reduce the escape number of the violating rooms in \(B(f)\) within this final step. Consequently, we generate \emph{only} the canonical \(XY+\) and \(XY-\) child floorplans \(f_c\) aligned along the rays in \(\mathcal{M}_{\mathrm{rescue}}(f)\), and verify \(B(f_c) = \emptyset\) in Case~\ref{algo_case1}.

\medskip
\noindent
\refstepcounter{rLscenario}
\label{escape_scenario3}
\textbf{Scenario \therLscenario:} \(\mathcal{M}_{\mathrm{rescue}}(f) \neq \emptyset\) and \(k = n - |f| \geq 2\) (Full Expansion with Next-Step Ray Pruning).

At least two room insertions remain. A valid descendant in \(S^e_n\) may therefore insert one or more non-ray rooms (such as rectangular, \(X\)-oriented, or corner rooms that do not block the rescuing rays) before applying a rescuing \(XY+\) or \(XY-\) insertion at a later step, or may rescue distinct rooms in \(B(f)\) using separate rays across multiple steps. Hence, we generate all canonical child floorplans \(f_c\) of \(f\) in \(T_n\) and recurse on each of them. If any generated child \(f_c\) blocks or destroys the remaining rescuing rays, it is automatically detected and safely pruned at the next recursive step via Scenario~\ref{escape_scenario1}.

\medskip
\noindent
We now summarize the directional escape-number and ray-reachability computations used in child generation. For any floorplan \(f\) with \(m = |f|\) rooms, the room adjacency graph is planar and has \(O(m)\) edges. To handle possible directional cycles formed by interlocking $L$-shaped rooms, Algorithm~\ref{algorithm_bfs} computes \(\mathrm{esn}(r)\) via four separate multi-source breadth-first searches on the reversed directional graphs \(G_q^{\text{rev}}\) of the four monotone quadrants (\({SE, NE, NW, SW}\)), initialized with distance \(0\) at all outer-boundary rooms; this determines \(B(f)\) in \(O(m) \leq O(n)\) time and \(O(m)\) working space per node. Whenever \(B(f) \neq \emptyset\), Algorithm~\ref{algorithm_finding} collects all maximal south and east rays \(\mathcal{M}(f)\) (where \(|\mathcal{M}(f)| \leq 2m\)) and, for each ray \(S \in \mathcal{M}(f)\), runs four bounded reversed multi-source breadth-first searches from \(A(S)\) up to depth \(e - 1\) on \(G_q^{\text{rev}}\). Instead of storing each set \(\mathcal{M}(r)\) explicitly, it maintains a boolean indicator \(\mathrm{rescued}[r]\) for every \(r \in B(f)\) and a single ray set \(\mathcal{M}_{\mathrm{rescue}}(f)\), thereby computing \(\mathcal{M}_{\mathrm{rescue}}(f)\) in \(O(|\mathcal{M}(f)| \cdot m) \leq O(m^2) \leq O(n^2)\) worst-case time and \(O(m)\) working space. This guarantees that every valid floorplan in \(S^e_n\) is generated without duplication while every subtree detected as unrescuable by the ray-lookahead condition is safely pruned.

\begin{figure}[htbp]
    \centering
    \includegraphics[
        width=0.5\linewidth,
        trim=0 0 0 0,
        clip
    ]{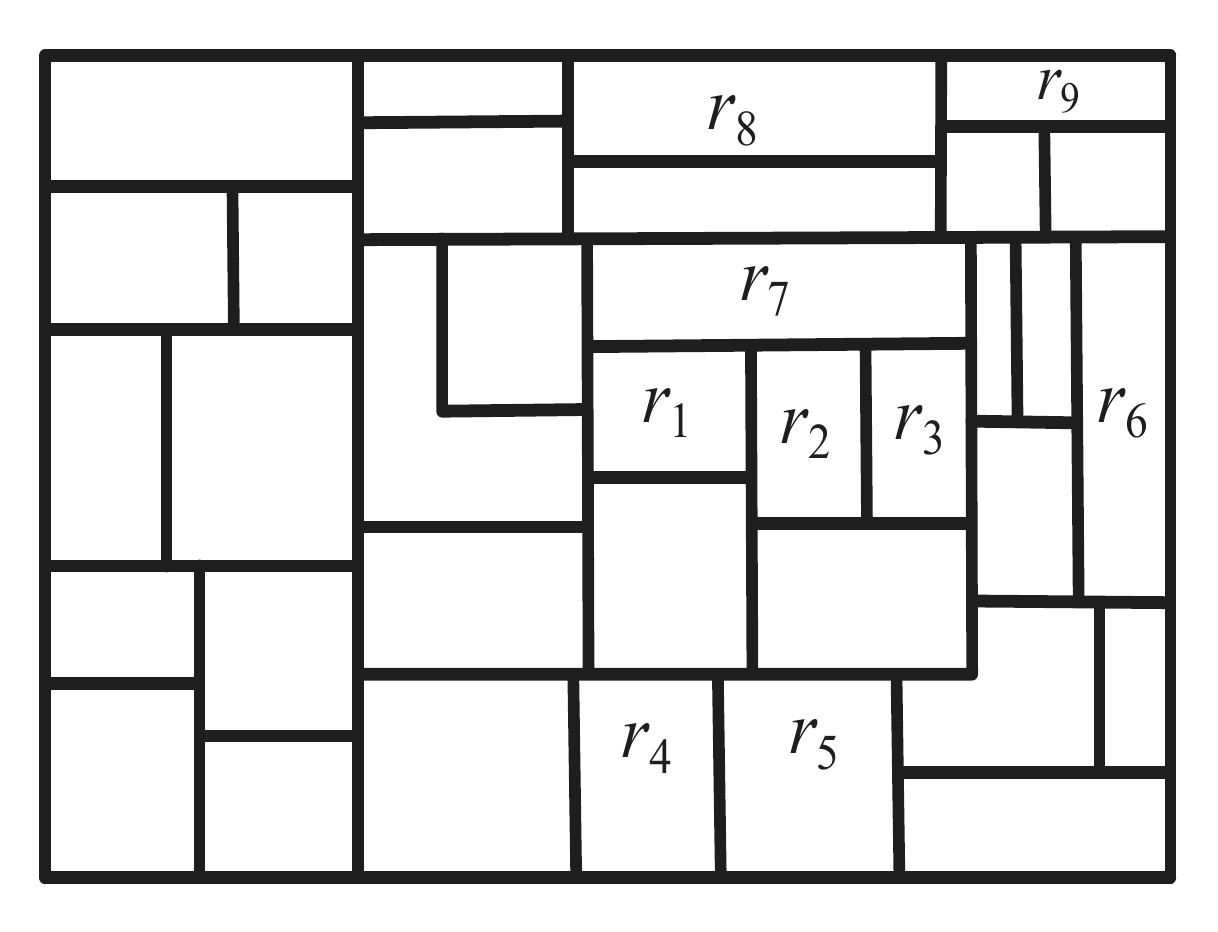}
    \caption{A floor plan $f$.}
    \label{FloorPlanf}
\end{figure}
\FloatBarrier

\begin{figure}[!htbp]
    \centering
    \captionsetup{aboveskip=7pt, belowskip=0pt}
    \captionsetup[subfigure]{aboveskip=2pt, belowskip=0pt, font=scriptsize, justification=centering}

    \begin{subfigure}[t]{0.325\textwidth}
        \centering
        \includegraphics[width=\linewidth, height=2.35cm, keepaspectratio]{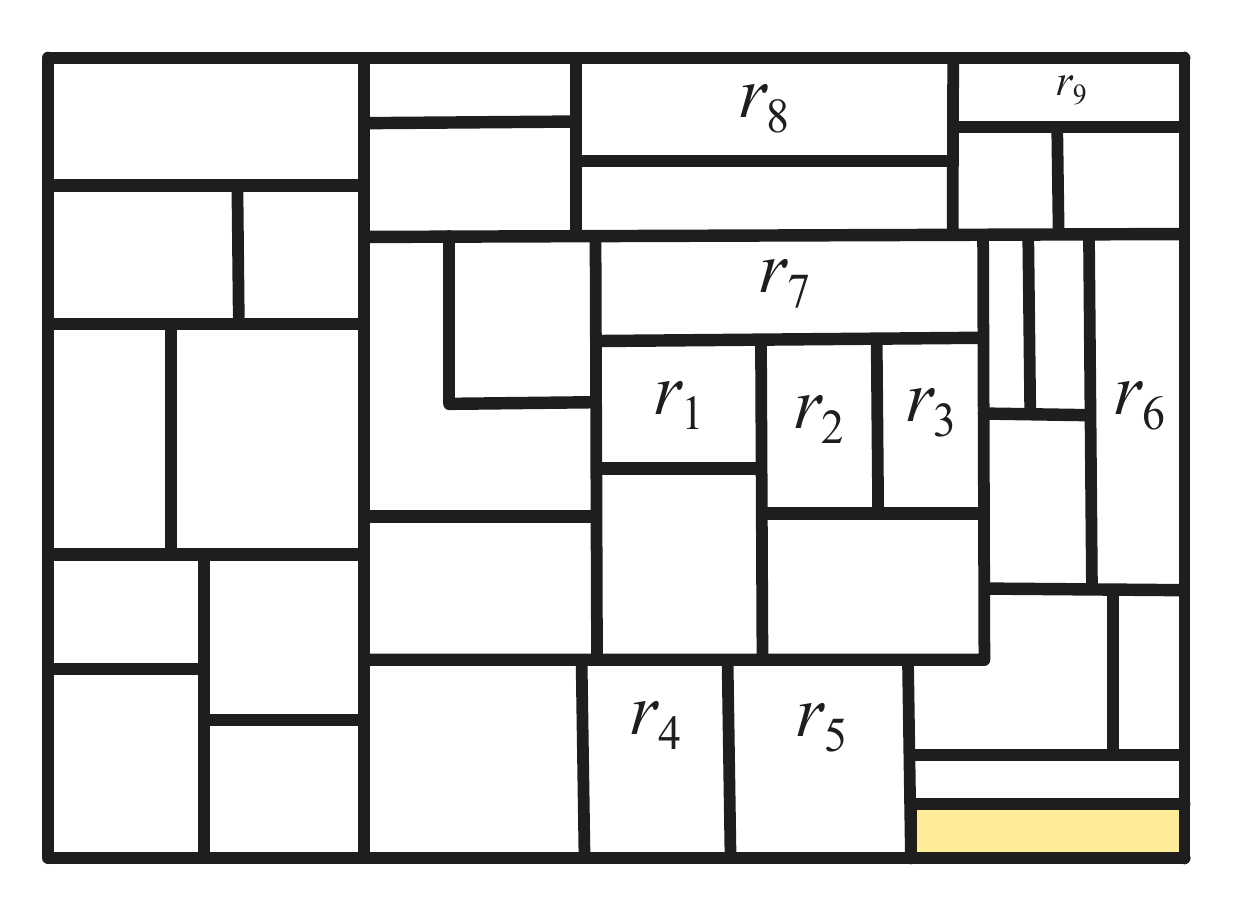}
        \caption{$C(1,1,0,0,Convex)$}
        \label{C(1,1,0,0,Convex)}
    \end{subfigure}\hfill
    \begin{subfigure}[t]{0.325\textwidth}
        \centering
        \includegraphics[width=\linewidth, height=2.35cm, keepaspectratio]{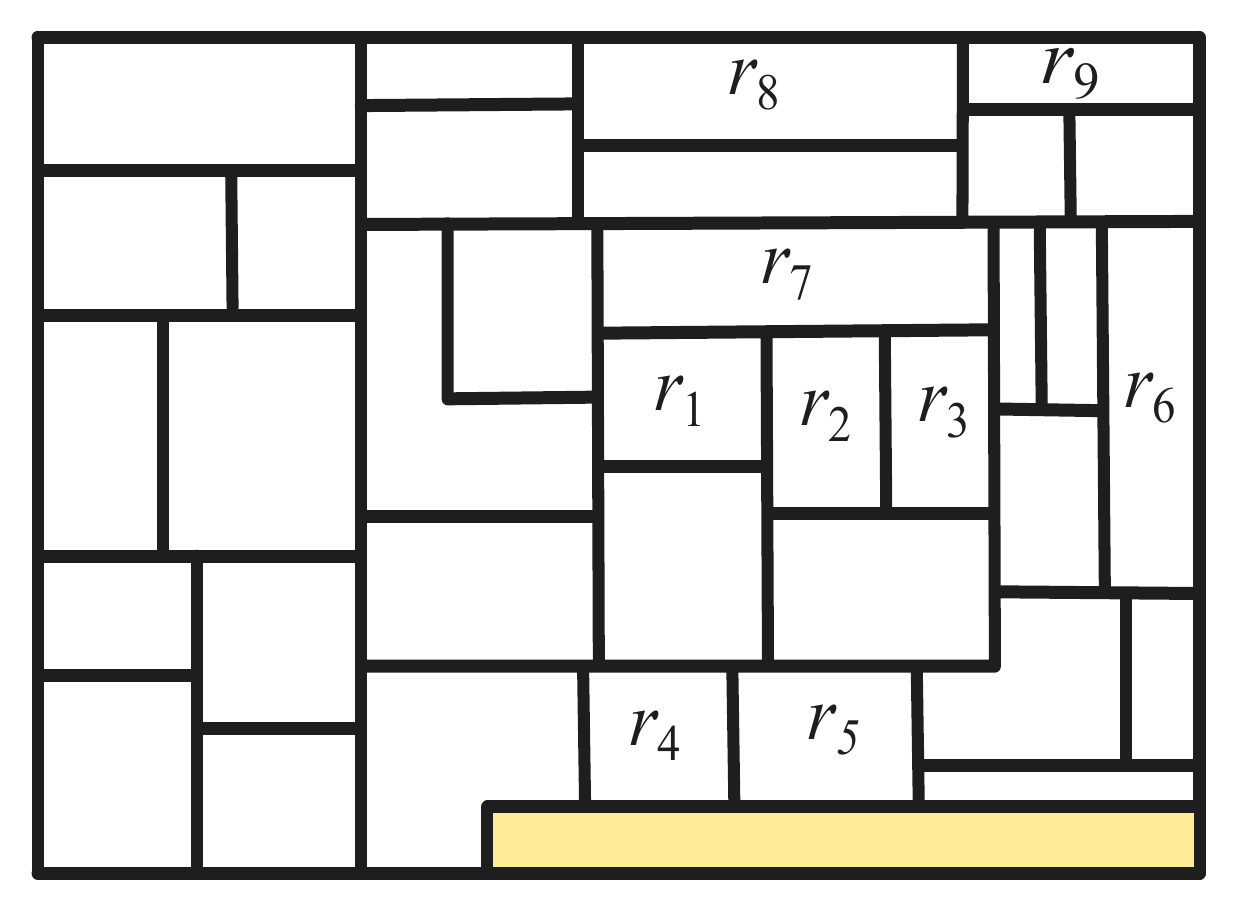}
        \caption{$C(4,1,0,0,Concave_W)$}
        \label{C(4,1,0,0,Concave_W)}
    \end{subfigure}\hfill
    \begin{subfigure}[t]{0.325\textwidth}
        \centering
        \includegraphics[width=\linewidth, height=2.35cm, keepaspectratio]{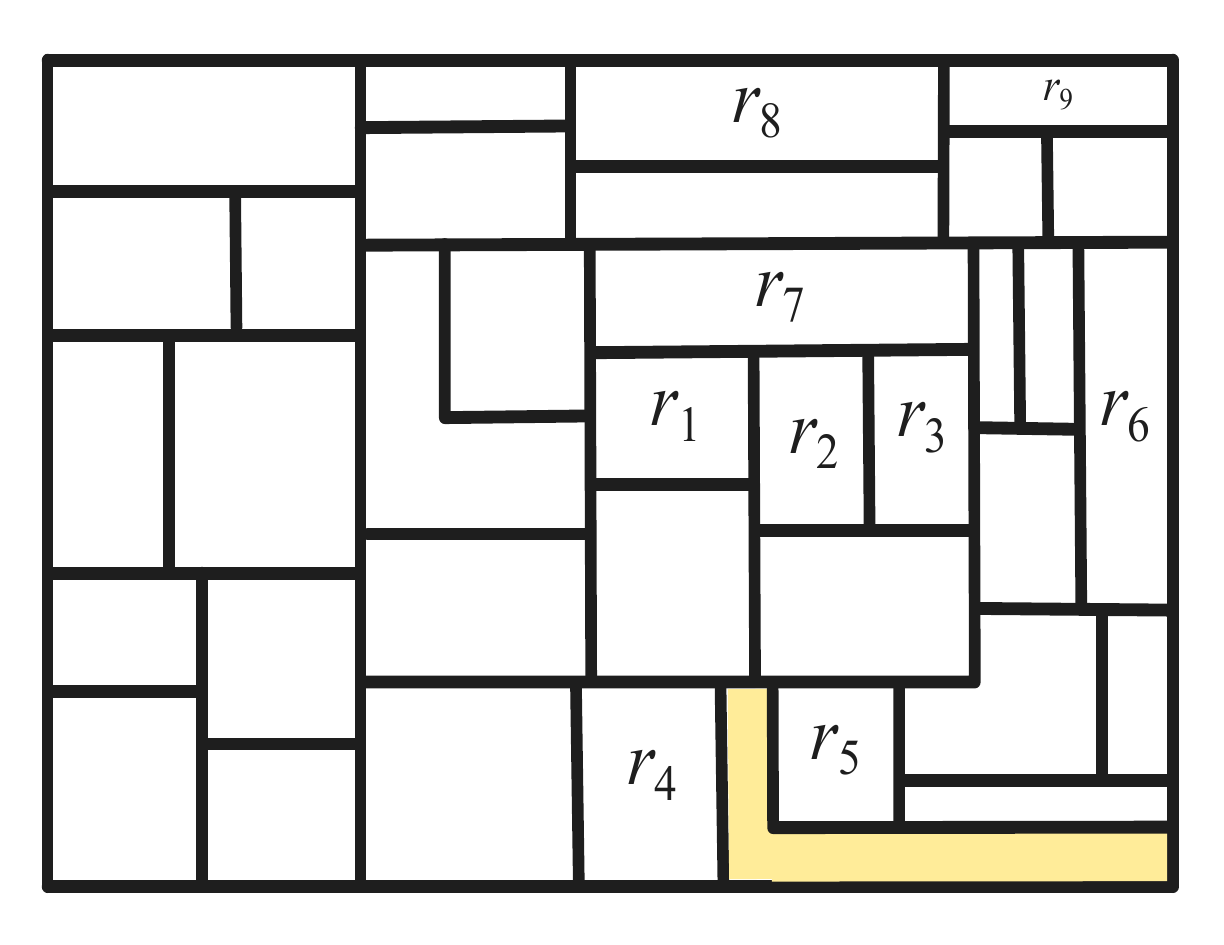}
        \caption{$C(1,1,2,1,Convex_{XY+})$}
        \label{C(1,1,2,1,Convex_XY+)}
    \end{subfigure}

    \vspace{1.5mm}

    \begin{subfigure}[t]{0.325\textwidth}
        \centering
        \includegraphics[width=\linewidth, height=2.35cm, keepaspectratio]{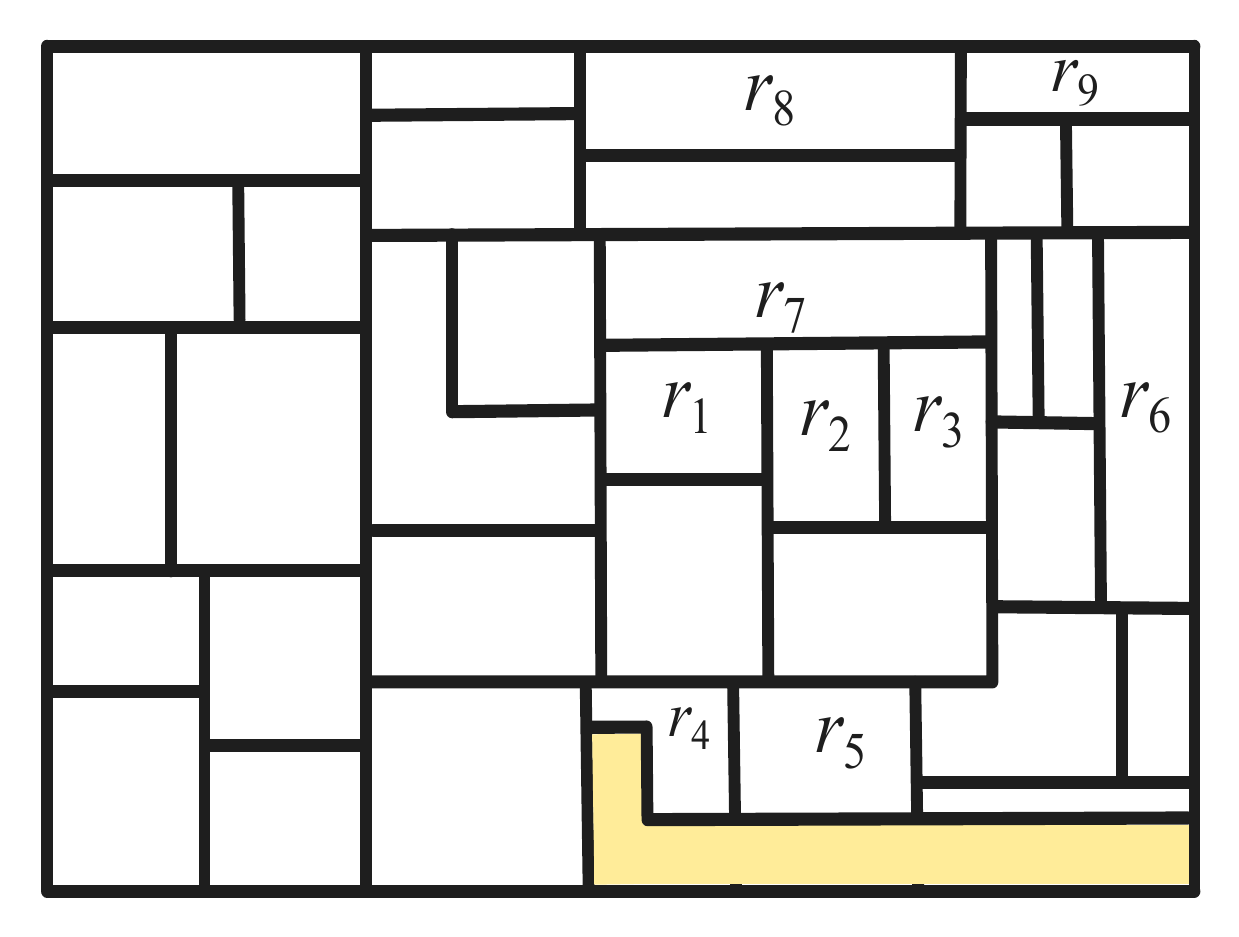}
        \caption{$C(1,1,3,1,Concave_{N,XY+})$}
        \label{C(1,1,3,1,Concave_N,XY+)}
    \end{subfigure}\hfill
    \begin{subfigure}[t]{0.325\textwidth}
        \centering
        \includegraphics[width=\linewidth, height=2.35cm, keepaspectratio]{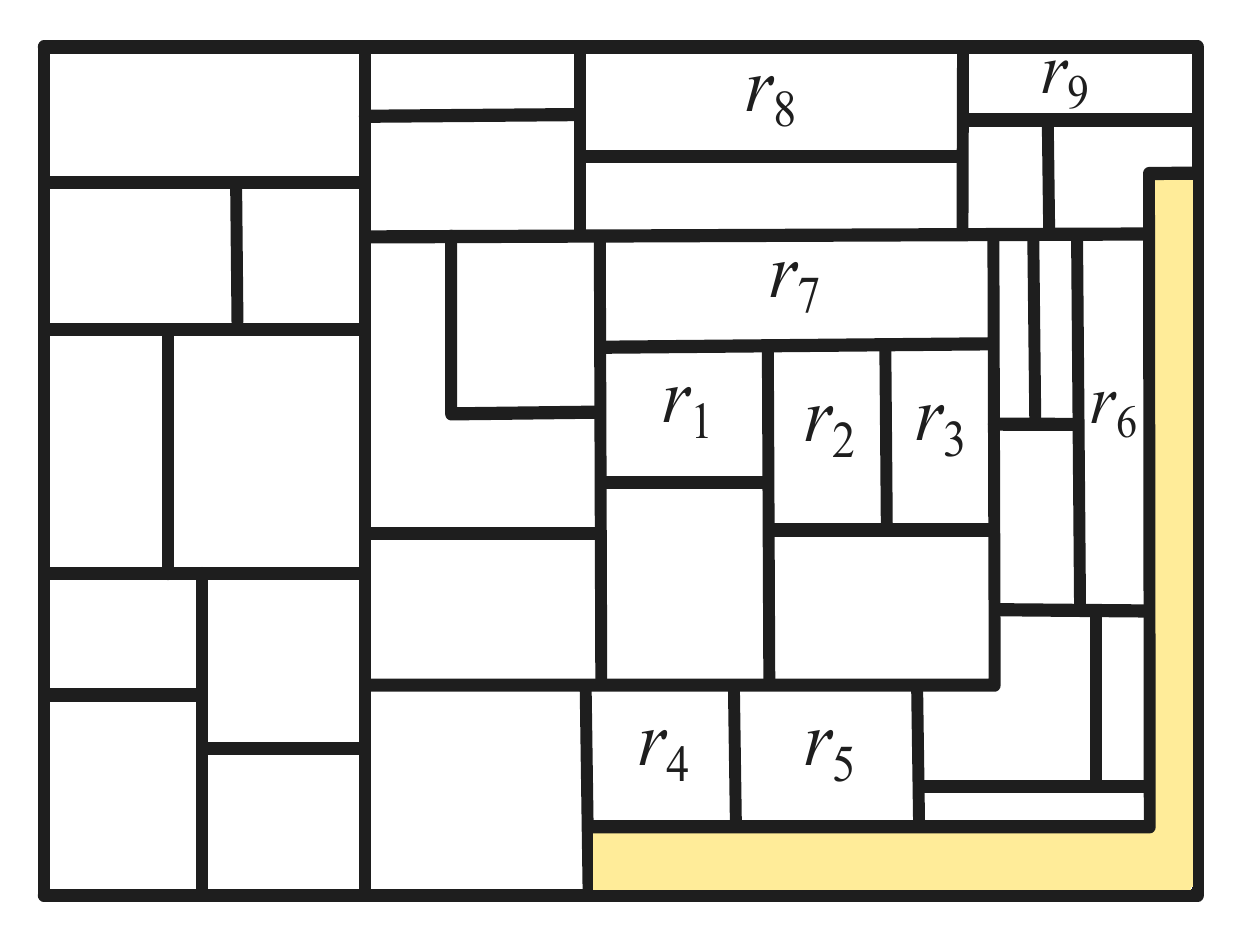}
        \caption{$C(1,1,3,4,Concave_{N,X-})$}
        \label{C(1,1,3,4,Concave_N,X-)}
    \end{subfigure}\hfill
    \begin{subfigure}[t]{0.325\textwidth}
        \centering
        \includegraphics[width=\linewidth, height=2.35cm, keepaspectratio]{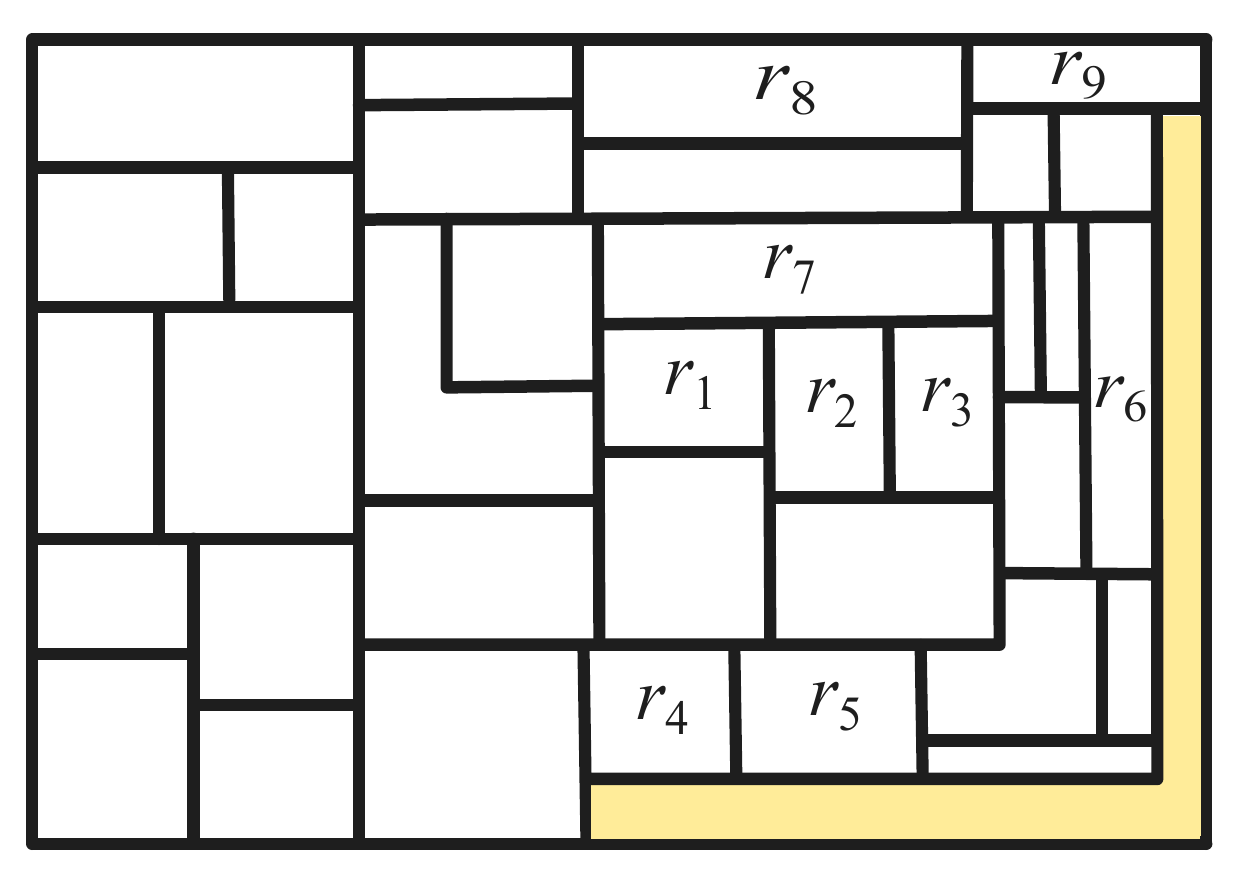}
        \caption{$C(1,1,3,4,Convex_{X-})$}
        \label{C(1,1,3,4,Convex_X-)}
    \end{subfigure}

    \vspace{1.5mm}

    \begin{subfigure}[t]{0.325\textwidth}
        \centering
        \includegraphics[width=\linewidth, height=2.35cm, keepaspectratio]{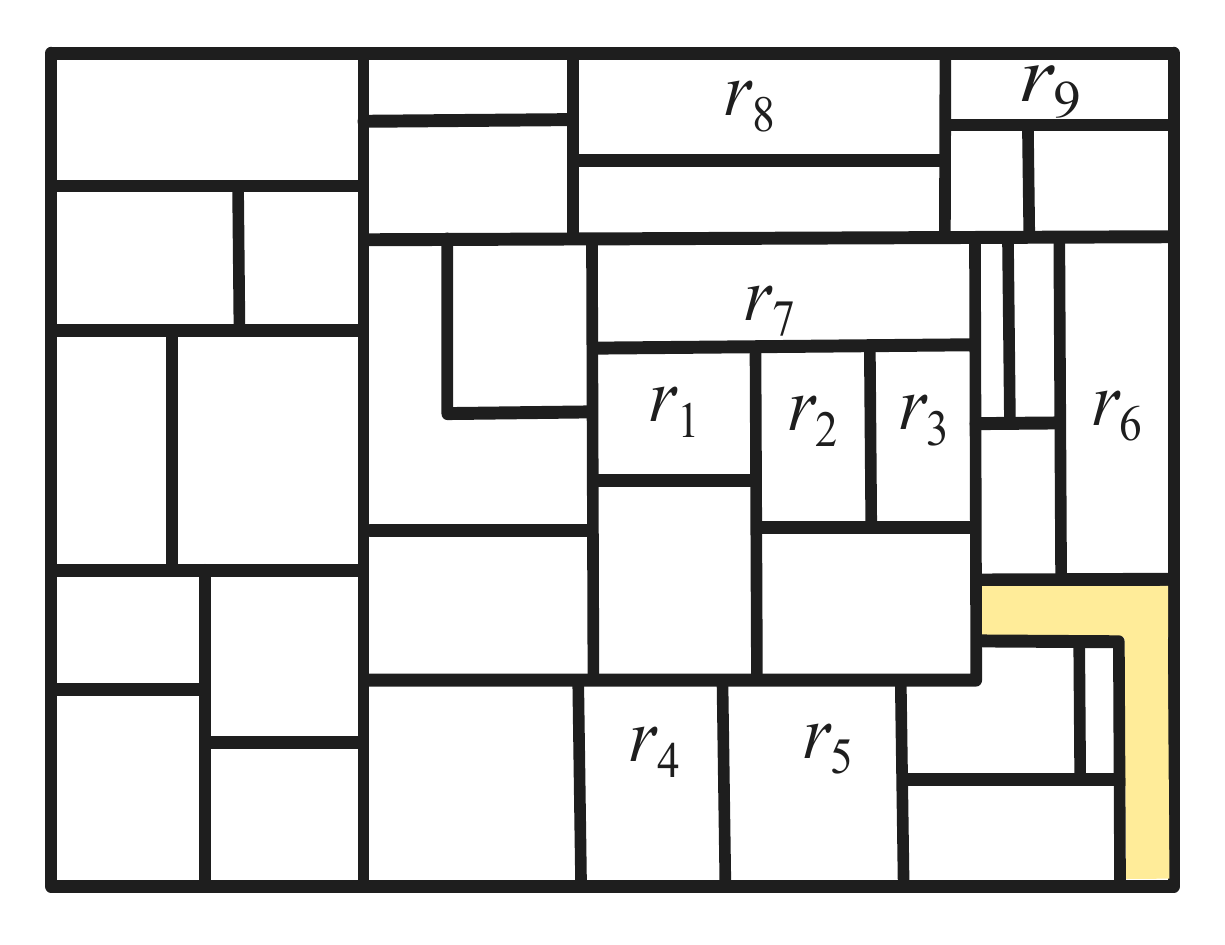}
        \caption{$C(2,1,2,2,Convex_{XY-})$}
        \label{C(2,1,2,2,convex_XY-)}
    \end{subfigure}\hspace{0.0125\textwidth}%
    \begin{subfigure}[t]{0.325\textwidth}
        \centering
        \includegraphics[width=\linewidth, height=2.35cm, keepaspectratio]{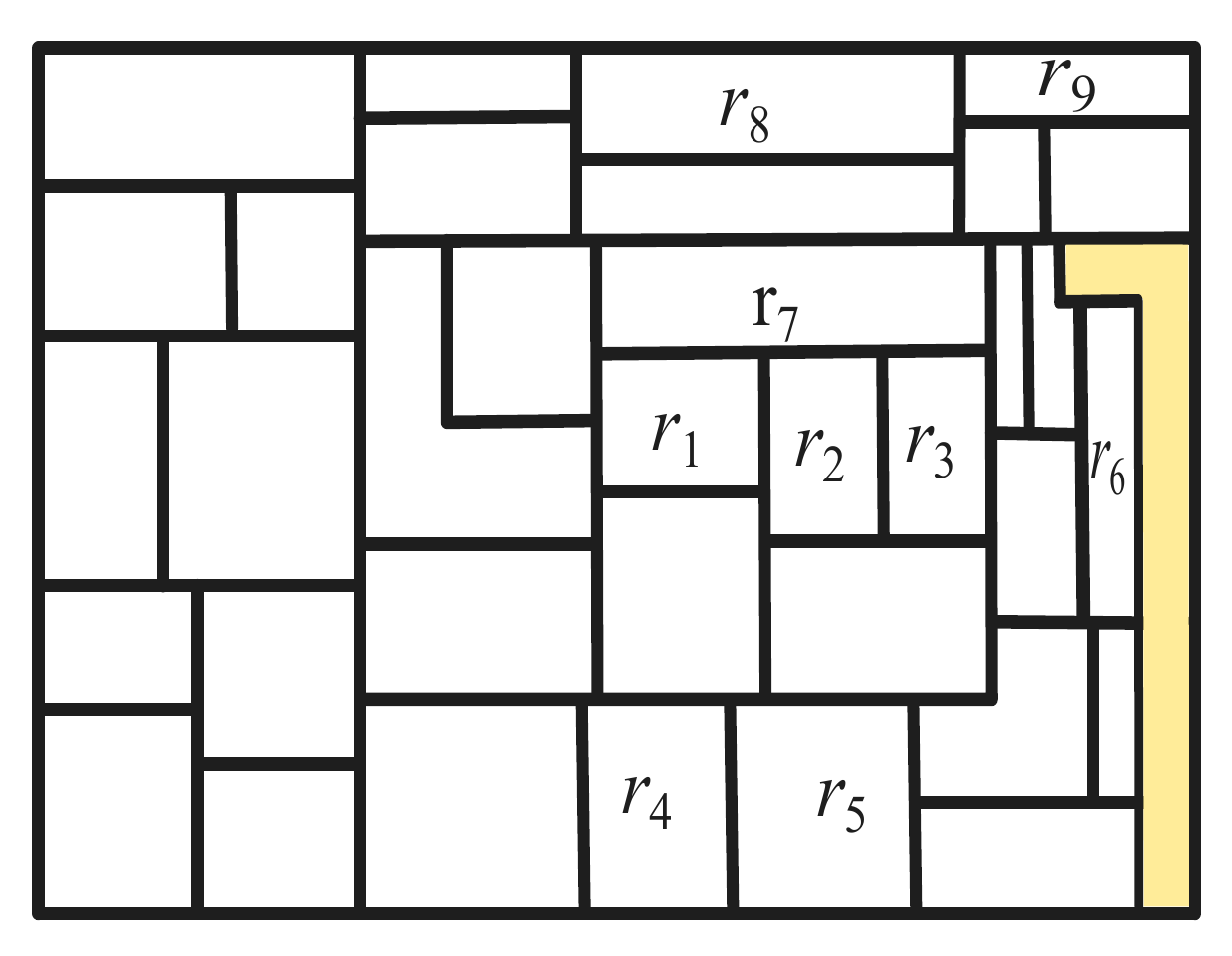}
        \caption{$C(2,1,2,3,concave_{W,XY-})$}
        \label{C(2,1,2,3,Concave_W,XY-)}
    \end{subfigure}

    \caption{Some mixed child floor plans.}
    \label{Child_floorplans}
\end{figure}

In Fig.~\ref{FloorPlanf} with $e=2$ and $\mathrm{esn}(f)=2$, every room satisfies $\mathrm{esn}(r) \leq 2$ ($B(f) = \emptyset$): $r_1$ exits south via $r_4$, $r_2$ exits south/southwest via $r_5$ or $r_4$, $r_3$ exits both south via $r_5$ and east via $r_6$, and $r_7$ exits north via $r_8$ or $r_9$. Each candidate lower-right corner child $r_{lr}$ in Fig.~\ref{Child_floorplans} is denoted by $C(U_t, U_l, I_w, I_h, C_s)$, where $U_t$ and $U_l$ count the rooms adjacent to the topmost horizontal and westmost vertical edges of $r_{lr}$, $I_w$ and $I_h$ count the rooms adjacent to its inner horizontal and inner vertical edges (with $I_w = I_h = 0$ for rectangles, and rooms touching two edges counted for each), and $C_s$ records its convexity/concavity and orientation $\omega \in \{X-, XY+, XY-\}$.

\begin{figure}[htbp]
    \centering
    \captionsetup{aboveskip=5pt, belowskip=0pt}
    \includegraphics[angle=90, width=\textwidth, height=4.32cm, keepaspectratio]{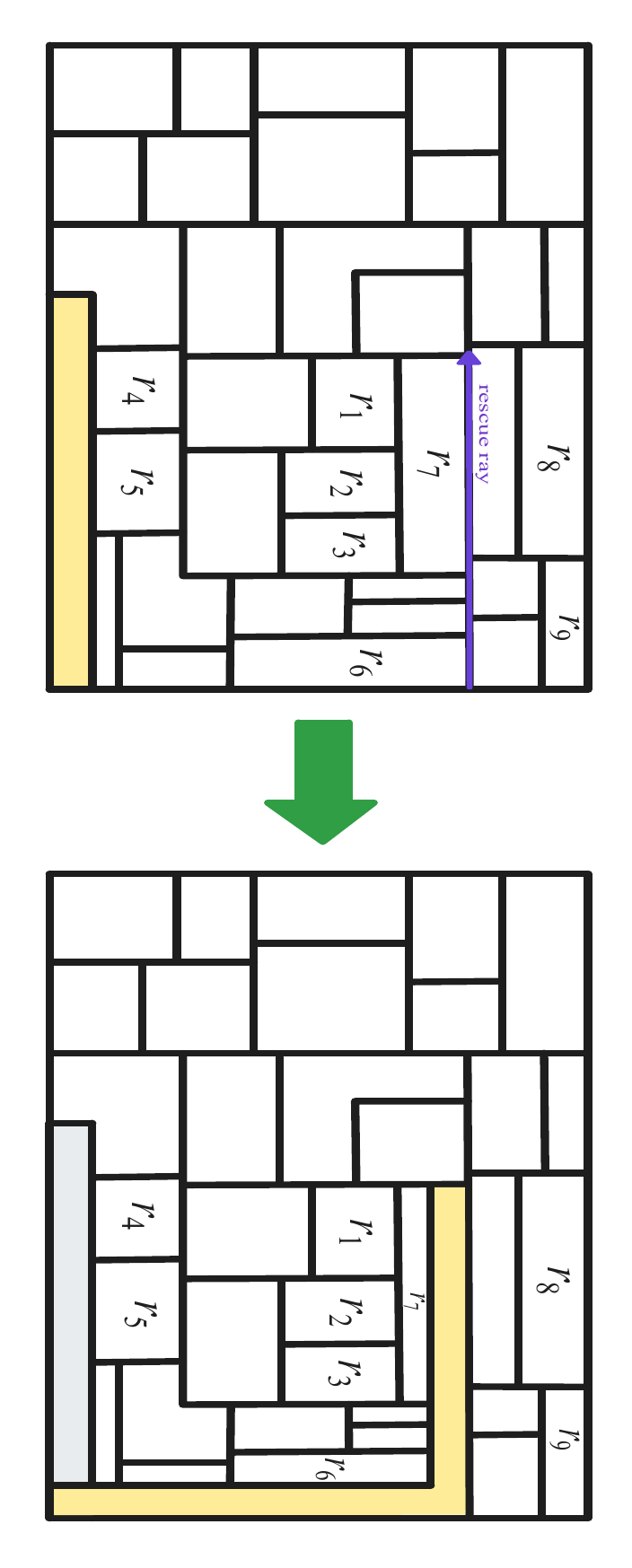}
    \caption{Rescue process of Fig.~\ref{C(4,1,0,0,Concave_W)}}
    \label{ray_lockhead1}
\end{figure}

\begin{figure}[htbp]
    \centering
    \captionsetup{aboveskip=5pt, belowskip=0pt}
    \includegraphics[angle=90, width=\textwidth, height=4.32cm, keepaspectratio]{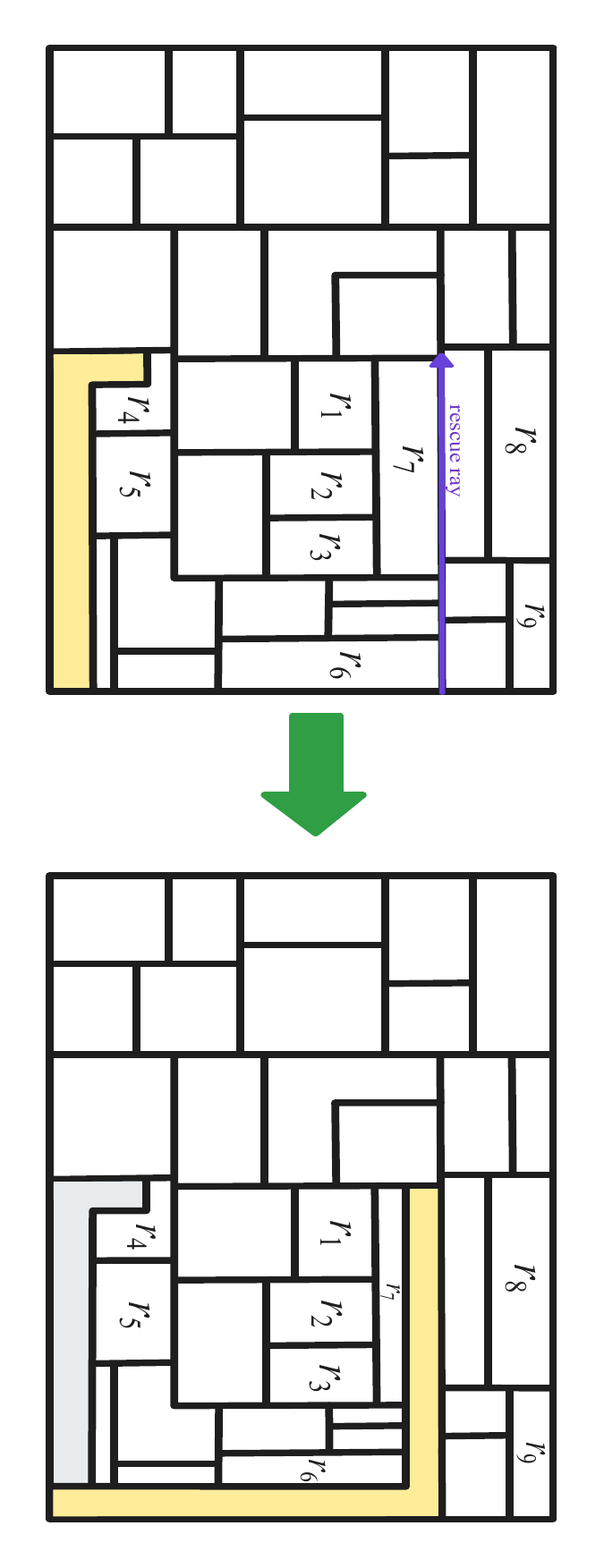}
    \caption{Rescue process of Fig.~\ref{C(1,1,3,1,Concave_N,XY+)}}
    \label{ray_lockhead2}
\end{figure}

Fig.~\ref{Child_floorplans} classifies the eight child insertions into three outcomes under our ray-lookahead algorithm (Algorithm~\ref{algorithm-3}). Four children remain immediately safe ($B(f_c) = \emptyset$, Normal Mode): (a)~$C(1,1,0,0,\mathrm{Convex})$ leaves $r_4, r_5, r_6$ unblocked; (c)~$C(1,1,2,1,\mathrm{Convex}_{XY+})$ covers $r_5$ yet touches the room beneath $r_2$ and $r_3$ via its vertical arm; (g)~$C(2,1,2,2,\mathrm{Convex}_{XY-})$ preserves all outer exits; and (h)~$C(2,1,2,3,\mathrm{Concave}_{W,XY-})$ covers $r_6$ while $r_3$ retains its $2$-crossing south exit through $r_5$. Two children temporarily create violating rooms ($B(f_c) = \{r_1, r_2\}$ with $\mathrm{esn} = 3$) but are retained as rescuable: (b)~$C(4,1,0,0,\mathrm{Concave}_W)$ and (d)~$C(1,1,3,1,\mathrm{Concave}_{N,XY+})$ both block $r_4$ and $r_5$, yet the unblocked east ray along the top of $r_7$ lies within $e - 1 = 1$ crossing of both $r_1$ and $r_2$ ($\mathcal{M}_{\mathrm{rescue}}(f_c) \neq \emptyset$), enabling a single subsequent $XY-$ insertion to restore $\mathrm{esn} \leq 2$ (Fig.~\ref{ray_lockhead1} and Fig.~\ref{ray_lockhead2}). In contrast, (e)~$C(1,1,3,4,\mathrm{Concave}_{N,X-})$ and (f)~$C(1,1,3,4,\mathrm{Convex}_{X-})$ simultaneously block $r_4, r_5, r_6$, and all rescuing east rays (including the ray above $r_7$), yielding $B(f_c) = \{r_1, r_2, r_3\}$ with $\mathcal{M}(r_2) = \mathcal{M}(r_3) = \emptyset$; hence Algorithm~\ref{algorithm_finding} returns $\mathcal{M}_{\mathrm{rescue}}(f_c) = \emptyset$, and both are immediately pruned.

In general, at each canonical floorplan $f \in T_n$, Algorithm~\ref{algorithm_bfs} computes $B(f)$ via four-quadrant (${SE, NE, NW, SW}$) multi-source BFS in $O(|f|)$ time. At $|f| = n$, Algorithm~\ref{algorithm-3} outputs $f$ if $B(f) = \emptyset$ (whether rectangular, $L$-shaped, or mixed). For $|f| < n$, it recurses on all canonical children when $B(f) = \emptyset$; when $B(f) \neq \emptyset$, Algorithm~\ref{algorithm_finding} computes $\mathcal{M}_{\mathrm{rescue}}(f)$ in $O(|\mathcal{M}(f)| \cdot |f|) \leq O(|f|^2)$ time and $O(|f|)$ working space, pruning immediately if $\mathcal{M}_{\mathrm{rescue}}(f) = \emptyset$, restricting to ray-aligned $XY+$/$XY-$ children when $k = n - |f| = 1$, and expanding all canonical children when $k \geq 2$ so any ray-blocking branch is pruned at the next step.

Now we can give the following theorems.

\begin{theorem}\label{theorem_completeness}
    For a given floorplan $f \in T_n$ with $m \leq n$ rooms, the algorithm returns all valid descendant floorplans of $f$ in $S^e_n$ (with exactly $n$ rooms and escape number at most $e$), without duplication.
\end{theorem}
\begin{proof}
    At each visited floorplan $f$, four-quadrant multi-source BFS computes the exact escape number of every room and identifies the violating set $B(f)$. At $n$ rooms, $f$ is a valid output if and only if $B(f)$ is empty, and branching only on canonical children of their unique parent floorplans ensures that no duplicate is possible. When $f$ has fewer than $n$ rooms and $B(f)$ is empty, the algorithm generates all canonical children of $f$. If $B(f)$ is non-empty and every room in $B(f)$ has a rescuing ray ($\mathcal{M}_{\mathrm{rescue}}(f) \neq \emptyset$), the algorithm explores all canonical children while $|f| \leq n - 2$ and inserts only ray-aligned $XY+$ or $XY-$ rescue rooms at $n - 1$ rooms to save $B(f)$. Conversely, if $B(f)$ is non-empty and no rescue insertion is possible ($\mathcal{M}_{\mathrm{rescue}}(f) = \emptyset$), then no subsequent $XY+$ or $XY-$ $L$-shaped insertion can ever reduce the escape number of every room in $B(f)$ to at most $e$, so no descendant of $f$ can be valid and we safely prune it. Thus, the algorithm returns all and only valid $n$-room descendant floorplans of $f$ without duplication.
\end{proof}

\begin{theorem}\label{theorem_bfs_time}
For a given floorplan $f \in T_n$ with $m$ rooms, represented by its ordered boundary-contact lists, the four-quadrant (${SE, NE, NW, SW}$) escape numbers of all rooms, the violating room set $B(f)$, and the rescuing ray set $\mathcal{M}_{\mathrm{rescue}}(f)$ can be computed in $O(m^2)$ worst-case time and $O(m)$ working space.
\end{theorem}

\begin{proof}
    For a given floorplan $f \in T_n$ having $m$ rooms, the four-quadrant (${SE, NE, NW, SW}$) escape numbers of all rooms are computed via multi-source BFS (Algorithm~\ref{algorithm_bfs}). Because $L$-shaped rooms can create directional cycles inside the floorplan, multi-source BFS is used instead of DAG-based dynamic programming to compute exact escape numbers and obtain the violating room set $B(f) = \{r \in f : \mathrm{esn}(r) > e\}$. By Euler's formula for planar graphs, the number of room-to-room wall contacts in an $m$-room floorplan ($m \geq 3$) is at most $3m - 6 = O(m)$. Consequently, each directional BFS visits every room and adjacency edge at most once in $O(m)$ time, so running BFS across the four quadrants and constructing $B(f)$ takes $4 \cdot O(m) = O(m)$ time in total. Whenever $B(f) \neq \emptyset$, Algorithm~\ref{algorithm_finding} collects all $|\mathcal{M}(f)| \leq 2m$ maximal south and east rays in $O(m)$ time and runs four bounded multi-source BFSs for each ray to check monotone reachability within $e - 1$ wall crossings, taking $O(|\mathcal{M}(f)| \cdot m) \leq O(m^2)$ worst-case time. Storing the distance arrays, $B(f)$, the boolean $\mathrm{rescued}$ flags, $\mathcal{M}_{\mathrm{rescue}}(f)$, and the planar adjacency lists—and reusing the same BFS scratchpad across quadrants and rays—requires $O(m)$ working space in total. For clearer understanding, look at Algorithms~\ref{algorithm_bfs} and~\ref{algorithm_finding}.
\end{proof}

\begingroup
\noindent\hrule height 0.8pt
\vspace{2pt}
\refstepcounter{myalg}\label{algorithm_bfs}
\noindent\textbf{Algorithm \themyalg} \textsc{ComputeEscapeNumbers}\((R)\)
\vspace{2pt}
\hrule height 0.4pt
\vspace{1pt}
\begin{algorithmic}[1]\small\setlength{\itemsep}{0.5pt}\setlength{\parskip}{0pt}
\Require Floorplan \(R = (V, \text{adj})\) with positive-length $N$, $S$, $E$, $W$ neighbor relations and outer-wall contacts
\Ensure Exact escape number \(\mathrm{esn}(r)\) for every room \(r \in V\) in \(O(|V|)\) time
\State \(O \gets \{r \in V \mid r \text{ has positive-length contact with any outer wall}\}\)
\ForAll{\(q \in \{\text{SE}, \text{NE}, \text{NW}, \text{SW}\}\)}
    \State Let \((d_1, d_2)\) be the two allowed monotone directions of quadrant \(q\)
    \State Build reversed directional graph \(G_q^{\text{rev}}\): add edge \(v \to u\) iff \(v\) is a \(d_1\)- or \(d_2\)-neighbor of \(u\) in \(R\)
    \State Initialize \(\mathrm{dist}_q[r] \gets \infty\) for all \(r \in V\), and initialize empty queue \(Q\)
    \ForAll{\(r \in O\)}
        \State \(\mathrm{dist}_q[r] \gets 0\)
        \State \Call{Enqueue}{Q, r}
    \EndFor
    \While{\(Q\) is not empty} 
        \State \(v \gets \Call{Dequeue}{Q}\)
        \ForAll{\(u\) such that \((v \to u) \in G_q^{\text{rev}}\)}
            \If{\(\mathrm{dist}_q[u] = \infty\)}
                \State \(\mathrm{dist}_q[u] \gets \mathrm{dist}_q[v] + 1\)
                \State \Call{Enqueue}{Q, u}
            \EndIf
        \EndFor
    \EndWhile
\EndFor
\ForAll{\(r \in V\)}
    \State \(\mathrm{esn}(r) \gets \min\{\mathrm{dist}_{\text{SE}}[r], \mathrm{dist}_{\text{NE}}[r], \mathrm{dist}_{\text{NW}}[r], \mathrm{dist}_{\text{SW}}[r]\}\)
\EndFor
\State \Return \(\{\mathrm{esn}(r) \mid r \in V\}\)
\end{algorithmic}
\vspace{1pt}
\hrule height 0.8pt
\endgroup

\bigskip

\begingroup
\noindent\hrule height 0.8pt
\vspace{2pt}
\refstepcounter{myalg}\label{algorithm_finding}
\noindent\textbf{Algorithm \themyalg} \textsc{FindRescuingRays}\((R, B, e)\)
\vspace{2pt}
\hrule height 0.4pt
\vspace{1pt}
\begin{algorithmic}[1]\small\setlength{\itemsep}{0.5pt}\setlength{\parskip}{0pt}
\Require Floorplan \(R = (V, \text{adj})\), violating room set \(B \subseteq V\), and escape bound \(e\)
\Ensure Rescuing ray set \(\mathcal{M}_{\mathrm{rescue}}\) (or \(\varnothing\) if unrescuable) in \(O(|\mathcal{M}| \cdot |V|) \leq O(|V|^2)\) time and \(O(|V|)\) space
\State Collect all maximal rays \(\mathcal{M} \gets \{\mathrm{BL}(F_i) \to \mathrm{N} \mid 1 \leq i \leq x\} \cup \{\mathrm{TR}(F'_j) \to \mathrm{W} \mid 1 \leq j \leq y\}\)
\State Build (or reuse from Algorithm~\ref{algorithm_bfs}) the four reversed directional graphs \(G_q^{\text{rev}}\) for \(q \in \{\text{SE}, \text{NE}, \text{NW}, \text{SW}\}\)
\State Initialize \(\mathrm{rescued}[r] \gets \mathbf{false}\) for all \(r \in B\), and \(\mathcal{M}_{\mathrm{rescue}} \gets \varnothing\)
\ForAll{\(S \in \mathcal{M}\)}
    \State Let \(A(S) \subseteq V\) be the rooms adjacent to \(S\) (including the room at \(S\)'s terminating endpoint)
    \State \(\mathrm{useful} \gets \mathbf{false}\)
    \ForAll{\(q \in \{\text{SE}, \text{NE}, \text{NW}, \text{SW}\}\)}
        \State Initialize \(\mathrm{dist}[r] \gets \infty\) for \(r \in V\); set \(\mathrm{dist}[a] \gets 0\) and \Call{Enqueue}{Q, a} for all \(a \in A(S)\)
        \While{\(Q\) is not empty}
            \State \(v \gets \Call{Dequeue}{Q}\)
            \If{\(\mathrm{dist}[v] < e - 1\)}
                \ForAll{\(u\) such that \((v \to u) \in G_q^{\text{rev}}\) and \(\mathrm{dist}[u] = \infty\)}
                    \State \(\mathrm{dist}[u] \gets \mathrm{dist}[v] + 1\); \Call{Enqueue}{Q, u}
                \EndFor
            \EndIf
        \EndWhile
        \ForAll{\(r \in B\) with \(\mathrm{dist}[r] \leq e - 1\)}
            \State \(\mathrm{rescued}[r] \gets \mathbf{true}\); \(\mathrm{useful} \gets \mathbf{true}\)
        \EndFor
    \EndFor
    \If{\(\mathrm{useful}\)} \(\mathcal{M}_{\mathrm{rescue}} \gets \mathcal{M}_{\mathrm{rescue}} \cup \{S\}\) \EndIf
\EndFor
\If{\(\exists\, r \in B\) such that \(\mathrm{rescued}[r] = \mathbf{false}\)} \Return \(\varnothing\) \EndIf
\State \Return \(\mathcal{M}_{\mathrm{rescue}}\)
\end{algorithmic}
\vspace{1pt}
\hrule height 0.8pt
\endgroup

\begin{theorem}\label{theorem_finding}
For any floorplan $f \in T_n$ with $m$ rooms, generating all $d(f)$ canonical candidate child floorplans of $f$ takes $O(d(f))$ time, and validating each candidate child $f_c$ requires $O(m)$ time when $B(f_c) = \emptyset$ and $O(|\mathcal{M}(f_c)| \cdot m) \leq O(m^2)$ time when $B(f_c) \neq \emptyset$, for a total of $O(d(f) \cdot m^2)$ worst-case time and $O(m)$ working space.
\end{theorem}

\begin{proof}
Using in-place reverse-search updates, each canonical candidate child $f_c$ is generated from $f$ in $O(1)$ time, so generating all $d(f)$ candidate children of $f$ takes $O(d(f))$ time. By Theorem~\ref{theorem_bfs_time}, computing the four-quadrant escape numbers and the violating room set $B(f_c)$ for a candidate child $f_c$ (with $m + 1 = O(m)$ rooms) requires $O(m)$ time. When $B(f_c) = \emptyset$, no rescuing-ray search is needed, so validating $f_c$ finishes in $O(m)$ time. When $B(f_c) \neq \emptyset$, we execute Algorithm~\ref{algorithm_finding} to check whether $B(f_c)$ can be rescued in the future; since there are $|\mathcal{M}(f_c)| \leq 2(m+1) = O(m)$ maximal rays and each ray check takes $O(m)$ time, validating $f_c$ requires $O(|\mathcal{M}(f_c)| \cdot m) \leq O(m^2)$ time. Summing over all $d(f)$ candidate children gives $O(d(f) + d(f) \cdot m^2) = O(d(f) \cdot m^2)$ worst-case total time. Because each candidate child is validated sequentially in place and undone back to $f$ while reusing the same $O(m)$ buffers, the total working space is $O(m)$. For further understanding, check Algorithm~\ref{algorithm-3}.
\end{proof}

\begingroup
\noindent\hrule height 0.8pt
\vspace{2pt}
\refstepcounter{myalg}\label{algorithm-3}
\noindent\textbf{Algorithm \themyalg} \textsc{EnumerateSafeFloorplans}\((R, n, e)\)
\vspace{2pt}
\hrule height 0.4pt
\vspace{1pt}
\begin{algorithmic}[1]\small\setlength{\itemsep}{0.5pt}\setlength{\parskip}{0pt}
\Require Admissible floorplan \(R = (V, \text{adj})\) with \(|V| \leq n\); target room count \(n\); escape bound \(e\)
\Ensure Outputs all valid floorplans \(f^* \in S^e_n\) reachable from \(R\) without duplication
\State \(\mathrm{esn} \gets \Call{ComputeEscapeNumbers}{R}\) 
\State \(B \gets \{r \in V \mid \mathrm{esn}(r) > e\}\)
\If{\(|V| = n\)}
    \If{\(B = \varnothing\)} \textbf{output} \(R\) \EndIf
    \State \Return
\EndIf
\If{\(B = \varnothing\)} 
    \ForAll{canonical child \(R'\) of \(R\) generated by \textsc{find-all-child-floorplans}}
        \State \Call{EnumerateSafeFloorplans}{R', n, e}
    \EndFor
\Else 
    \State \(\mathcal{M}_{\mathrm{rescue}} \gets \Call{FindRescuingRays}{R, B, e}\)
    \If{\(\mathcal{M}_{\mathrm{rescue}} = \varnothing\)} \Return \EndIf
    \State \(k \gets n - |V|\) 
    \If{\(k = 1\)} 
        \ForAll{canonical \(XY+\) or \(XY-\) child \(R'\) of \(R\) aligned along a ray \(S \in \mathcal{M}_{\mathrm{rescue}}\)}
            \State \Call{EnumerateSafeFloorplans}{R', n, e}
        \EndFor
    \Else
        \ForAll{canonical child \(R'\) of \(R\) generated by \textsc{find-all-child-floorplans}}
            \State \Call{EnumerateSafeFloorplans}{R', n, e}
        \EndFor
    \EndIf
\EndIf
\end{algorithmic}
\vspace{1pt}
\hrule height 0.8pt
\endgroup
\vspace{10pt}

\begin{theorem}\label{corollary2}
For any floorplan $f \in S^e_n$, evaluating the sequence of floorplans from the root $f_1$ to $f$ along its removing sequence requires $O(n^2)$ total time if every intermediate floorplan satisfies $B(f_m) = \emptyset$, and $O(n^3)$ total time in the worst case when intermediate floorplans trigger ray lookahead ($B(f_m) \neq \emptyset$). Moreover, using in-place updates with $O(1)$-size undo entries, the algorithm uses $O(n)$ working space (or $O(n^2)$ space if floorplans are copied at each recursion level).
\end{theorem}

\begin{proof}
Starting from the root single-rectangle floorplan $f_1$ to $f = f_n \in S^e_n$ having $n$ rooms, we need $O(1)$ time for every in-place child generation along the removing sequence, so the total generation time from $f_1$ to $f_n$ is $O(n)$. According to Theorem~\ref{theorem_bfs_time} and Theorem~\ref{theorem_finding}, across all $m = 1, \dots, n$ steps along the sequence, the total time for checking, finding rescuing rays, and pruning invalid floorplans is $\sum_{m=1}^{n} O(m) = O(n^2)$ if every intermediate floorplan satisfies $B(f_m) = \emptyset$, and $\sum_{m=1}^{n} O(m^2) = O(n^3)$ when intermediate floorplans have $B(f_m) \neq \emptyset$. Thus, the total time is $O(n^3)$ in the worst case. For space complexity, the recursion depth from $f_1$ to $f_n$ is $n$. Under in-place updates, storing a single global floorplan of size at most $n$ requires $O(n)$ space, recording an $O(1)$ undo entry at each of the $n$ recursion levels requires $O(n)$ stack space, and by Theorems~\ref{theorem_bfs_time} and~\ref{theorem_finding} the reusable BFS and ray-lookahead working buffers require $O(n)$ space, giving $O(n)$ working space in total. If instead a fresh copy of $f_m$ is stored at each recursion level $m = 1, \dots, n$, the total space increases to $\sum_{m=1}^{n} O(m) = O(n^2)$.
\end{proof}

\FloatBarrier
\section{Data Structure}
\label{datastructure}
Let $m = |R(f)| \leq n$. For floorplan enumeration (\textsc{find-all-child-floorplans}), we represent an admissible floorplan $f$ (rectangular, $L$-shaped, or mixed) in $O(m)$ space as an embedded room-contact subdivision: each room record stores its identifier, shape $\sigma \in \{R, L\}$, orientation $\omega \in \{X-, XY+, XY-\}$ (when $L$-shaped), cyclic corners (four or six), and polygon sides; each side stores its endpoints, outward direction $d \in \{N, S, E, W\}$, and an ordered list of maximal positive-length contact intervals $(q, [a, b])$ with reciprocal room pointers ($q = \bot$ for the outer boundary), alongside cyclic junction records. We additionally maintain ordered south- and east-boundary room lists ($F_1, \dots, F_x$ right to left; $F'_1, \dots, F'_y$ bottom to top), active-edge and concave counts ($n_{\mathrm{r}}, w_{\mathrm{b}}, n_{\mathrm{l}}, w_{\mathrm{t}}, u_t, u_l$), candidate child tuples $C(U_t, U_l, I_w, I_h, C_s)$ (with $I_w = I_h = 0$ for rectangles), and an $O(1)$-per-level undo log for in-place insertion and backtracking ($O(n)$ total space). For escape-path safety (Algorithms~\ref{algorithm_bfs}--\ref{algorithm-3}), we maintain the outer-boundary room set $O$, planar directional neighbor sets $N_d(r)$ ($d \in \{N, S, E, W\}$, $O(m)$ edges), reversed quadrant graphs $G_q^{\mathrm{rev}}$ ($q \in \{{SE, NE, NW, SW}\}$), reusable $O(m)$ BFS distance arrays $\mathrm{dist}_q$ and FIFO queue $Q$, the violating room set $B(f)$, and—when $B(f) \neq \emptyset$—the maximal south/east ray list $\mathcal{M}(f)$, a reusable ray-adjacent room set $A(S)$, boolean rescue flags $\mathrm{rescued}[r]$ ($r \in B(f)$), and the rescuing ray set $\mathcal{M}_{\mathrm{rescue}}(f)$ in $O(m)$ working space.

\section{Conclusion}
\label{conclu}
We have presented an algorithm for enumerating all admissible floorplans in $S^e_n$ consisting of exactly $n$ rooms—where each room is rectangular or $L$-shaped (without X-junctions)—such that the escape number of every room is at most $e$ across the four monotone two-side directions (${SE, NE, NW, SW}$). The proposed approach extends the reverse-search framework to mixed rectangular and $L$-shaped rooms by combining canonical parent--child operations with cycle-safe four-quadrant multi-source BFS and ray-lookahead pruning. Updating escape distances and rescuing rays directly from the parent floorplan instead of recalculating them from scratch for every child, which will further reduce the running time are still open problems as future work.
\FloatBarrier

\section{Acknowledgement}
During the preparation of this manuscript, the authors used AI-based language assistance tools, including Gimini, ChatGPT, and Perplexity, solely to improve grammar, sentence structure, fluency, and spelling. These tools were not used to generate, develop, or contribute to any fundamental concept, methodology, algorithm, or technical result presented in this paper. All scientific content, ideas, and contributions are entirely the work of the authors, who take full responsibility for the content of this publication.

\section*{Declarations}
\begin{itemize}
  \item \textbf{Funding:} Not applicable.
  \item \textbf{Conflict of interest/Competing interests:} The authors declare that they have no competing interests.
  \item \textbf{Ethics approval and consent to participate:} Not applicable.
  \item \textbf{Consent for publication:} Not applicable.
  \item \textbf{Data availability:} Not applicable.
  \item \textbf{Materials availability:} Not applicable.
  \item \textbf{Code availability:} Not applicable.
  \item \textbf{Author contribution:} Arnob Dey, Shaheena Sultana, Md. Manzurul Hasan, and Shin-ichi Nakano contributed to the conceptualization, algorithm design, analysis, and manuscript preparation. All authors read and approved the final manuscript.
\end{itemize}

\end{document}